\makeatletter
\@ifundefined{newcounteralias}{}{%
  \AddToHook{package/thm-restate/after}{%
    \renewcommand\thmt@autorefsetup{%
      \@xa\def\csname\thmt@envname autorefname\@xa\endcsname\@xa{\thmt@thmname}%
    }%
  }%
}
\makeatother
\newif\ifC
\newif\ifAnon
\Anontrue  

\ifC
  \ifAnon
    \documentclass[a4paper,USenglish,cleveref,autoref,thm-restate,anonymous]{lipics-v2021}
  \else
    \documentclass[a4paper,USenglish,cleveref,autoref,thm-restate]{lipics-v2021}
  \fi
\else
  \documentclass[11pt]{article}
\fi

\ifC\else
\usepackage[margin=1in]{geometry}
\usepackage{amsmath}
\usepackage{amsthm}
\usepackage{thmtools,thm-restate}
\usepackage{xcolor}
\usepackage{graphicx}
\usepackage[hidelinks]{hyperref}
\usepackage[nameinlink]{cleveref}
\newtheorem{theorem}{Theorem}
\newtheorem{lemma}[theorem]{Lemma}
\newtheorem{corollary}[theorem]{Corollary}
\newtheorem{proposition}[theorem]{Proposition}
\fi
\usepackage{amssymb}
\usepackage[nocompress]{cite}
\usepackage{booktabs}
\usepackage{tikz}
\usetikzlibrary{arrows.meta,decorations.pathmorphing,decorations.pathreplacing}
\ifC
\let\paragraph\subparagraph
\fi

\newtheorem{question}{Question}
\crefname{question}{Question}{Questions}
\newcommand{\reach}{\leadsto}
\newcommand{\pair}[1]{\langle #1\rangle}
\newcommand{\RR}{\mathbb{R}}
\newcommand{\eps}{\varepsilon}

\title{Reachability and Distance Oracles for Transmission Graphs}

\ifC
\titlerunning{Reachability and Distance Oracles for Transmission Graphs}
\ifAnon
\author{Anonymous}{Anonymous affiliation}{}{}{}
\authorrunning{Anonymous}
\Copyright{Anonymous}
\else
\author{Shinwoo An}
{Department of Computer Science, Bar-Ilan University, Ramat Gan 5290002, Israel}
{shinwoo.an@biu.ac.il}
{https://orcid.org/0009-0007-5671-6074}
{}

\author{Avi Kadria}
{Department of Computer Science, Bar-Ilan University, Ramat Gan 5290002, Israel}
{avi.kadria3@gmail.com}
{https://orcid.org/0000-0001-8449-3284}
{}

\author{Wolfgang Mulzer}
{Institut f\"ur Informatik, Freie Universit\"at Berlin, Germany}
{mulzer@inf.fu-berlin.de}
{https://orcid.org/0000-0002-1948-5840}
{}

\author{Liam Roditty}
{Department of Computer Science, Bar-Ilan University, Ramat Gan 5290002, Israel}
{liam.roditty@biu.ac.il}
{https://orcid.org/0000-0002-5289-198X}
{}

\authorrunning{S. An, A. Kadria, W. Mulzer, and L. Roditty}
\Copyright{Shinwoo An, Avi Kadria, Wolfgang Mulzer, and Liam Roditty}
\fi
\hideLIPIcs
\else
\author{Shinwoo An \and Avi Kadria \and Wolfgang Mulzer \and Liam Roditty}
\date{}
\fi

\begin{document}
\ifC\else\pagenumbering{alph}\fi
\maketitle
\begin{abstract}
Transmission graphs model wireless networks in which each transmitter has its own range. In the transmission graph of a set of \(n\) points in the plane, each point \(p\) has a radius \(\rho_p\) and an arc to every point \(q\) with \(|pq|\le\rho_p\). Such a graph can have \(\Theta(n^2)\) arcs, although it is described by \(n\) points and their radii. A reachability oracle is a data structure that decides whether one point reaches another.

We obtain the first reachability oracle for arbitrary radii with truly subquadratic space and constant query time. It uses \(O_\eps(n^{3/2+\eps})\) space for every fixed \(\eps>0\).
We also give an algorithm that constructs it in subquadratic expected time.
The best previous oracle, by de Berg~[CGT'23], uses \(O(n^{3/2})\) space and \(O(\sqrt n)\) query time.
We show that, in every transmission graph, the family of sets of points reachable from a point and the family of sets of points that reach a point each have \emph{VC dimension} at most four. 

For the weighted distance, we obtain the first approximate distance oracle with subquadratic space and sublinear query time. It has stretch \(1+\eps\), uses \(O_\eps(n^{5/3}\log n)\) space, and answers queries in \(O_\eps(n^{1/3}\log\log n)\) time, for polynomial aspect ratio.
We also obtain new approximate distance oracles for the hop distance, with \(O_\eps(n^{5/3})\) space and \(O_\eps(n^{1/3})\) query time.

Finally, we show that every transmission graph has a planar digraph with the same reachability if the ratio of its largest to smallest radius is at most \(\sqrt3\), and that this bound is tight.
This answers a question of Kaplan, Mulzer, Roditty, and Seiferth~[SOCG'15, Algorithmica'20], who obtained \(O(n)\) space and constant query time below this ratio through such a planar digraph.
\end{abstract}
\ifC\else
\thispagestyle{empty}
\clearpage
\pagenumbering{arabic}
\fi

\section{Introduction}

Transmission graphs model wireless networks in which each transmitter has its own range. Let \(P\subseteq\RR^2\) be a set of \(n\) points, where each point \(p\in P\) has a transmission radius \(\rho_p>0\). The \emph{transmission graph} \(G\) of \(P\) has vertex set \(P\) and an arc \(p\to q\) whenever \(|pq|\le\rho_p\). With equal radii it is a unit disk graph, and in general it is a directed analogue of a disk graph. Unit disk graphs, disk graphs, and transmission graphs have been studied extensively~\cite{clark1990unit,gao2005wspd,peleg2010localized,cabello2015unitdisk,kaplan2018spanners,chan2019unitdisk,deberg2020framework,wang2020unitdisk,kaplan2020dynamicvoronoi,kaplan2020reachability,an2022reachability,deberg2023note,deberg2023clique}.

Two of the most basic questions about a directed graph concern its reachability and its distances, i.e., which points can reach which, and how far apart they are.
A transmission graph can have \(\Theta(n^2)\) arcs, although it is described by \(n\) points and their radii. In this paper we ask how compactly this information can be stored while still answering queries quickly. We first study the reachability of a transmission graph, and then its distances.

\subsection{Reachability Oracles}

\begin{figure}[t]
    \centering
    \begin{tikzpicture}[x=0.7cm,y=0.7cm,
        pt/.style={circle,fill=black,inner sep=1.3pt},
        arc/.style={-{Stealth[length=2mm]},semithick},
        bi/.style={{Stealth[length=2mm]}-{Stealth[length=2mm]},semithick},
        disk/.style={densely dotted,gray}]
        \coordinate (P) at (0,0);
        \coordinate (Q) at (1.6,0.6);
        \coordinate (R) at (-1.3,-0.4);
        \draw[disk] (P) circle[radius=2];
        \draw[disk] (Q) circle[radius=0.8];
        \draw[disk] (R) circle[radius=1.5];
        \draw[arc] (P) -- (Q);
        \draw[bi] (R) -- (P);
        \node[pt,label=below right:{\(p\)}] at (P) {};
        \node[pt,label=right:{\(q\)}] at (Q) {};
        \node[pt,label=left:{\(w\)}] at (R) {};
        \node at (0,-2.8) {\textbf{(a)}};
        \begin{scope}[shift={(7,-1.2)}]
            \foreach \i in {0,...,4} {
                \coordinate (K\i) at ({90+72*\i}:1.2);
            }
            \draw[disk] (K0) circle[radius=2.4];
            \foreach \i in {0,...,4} {
                \foreach \j in {0,...,4} {
                    \ifnum\i<\j \draw[semithick] (K\i) -- (K\j); \fi
                }
            }
            \foreach \i in {0,...,4} {
                \node[pt] at (K\i) {};
            }
            \node at (0,-1.6) {\textbf{(b)}};
        \end{scope}
        \begin{scope}[shift={(11.8,-1.2)}]
            \foreach \i in {0,...,4} {
                \coordinate (S\i) at ({90+72*\i}:1.5);
                \draw[bi,shorten <=2.5pt,shorten >=1.5pt] (0,0) -- (S\i);
            }
            \foreach \i in {0,...,4} {
                \node[pt] at (S\i) {};
            }
            \node[circle,draw=black,fill=white,inner sep=1.8pt] at (0,0) {};
            \node at (0,-1.6) {\textbf{(c)}};
        \end{scope}
    \end{tikzpicture}
    \caption{(a), (b) Transmission graphs, with transmission disks dotted (one disk shown in (b)). They are directed and need not be planar: (b) contains \(K_5\). (c) A planar representation of (b).}
    \label{fig:transmission}
\end{figure}
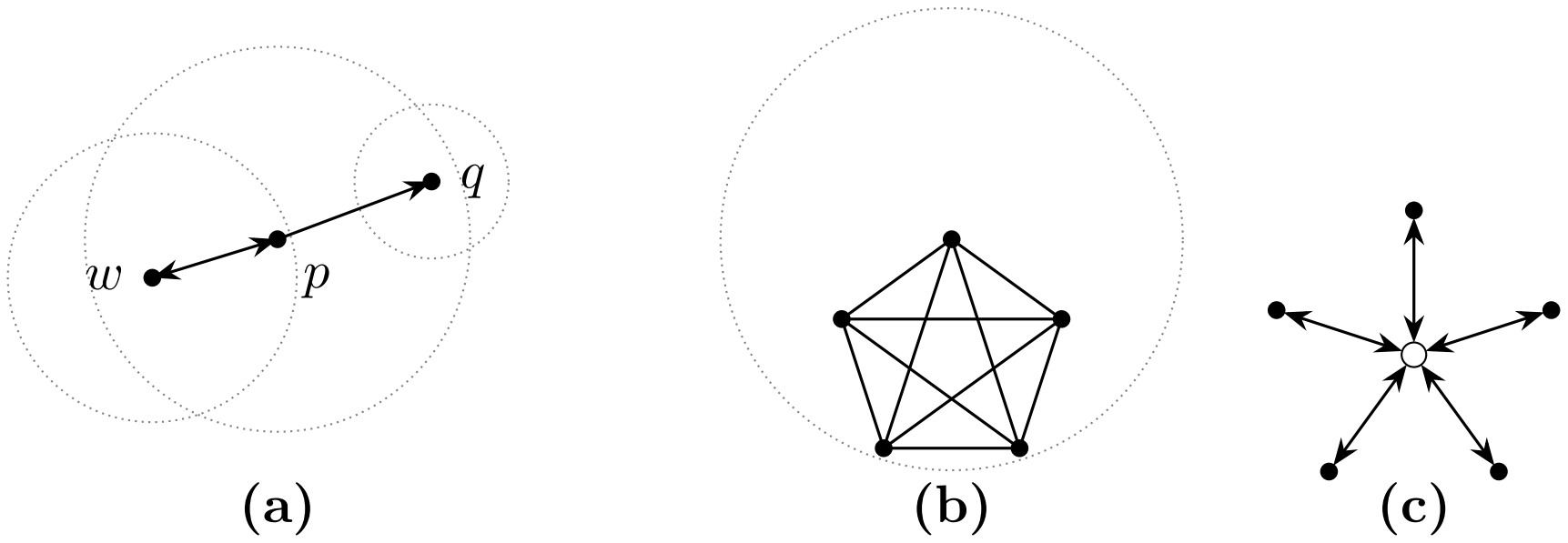

A \emph{reachability oracle} preprocesses \(P\) and its radii into a data structure that, given a \emph{source} \(s\in P\) and a \emph{target} \(t\in P\), decides whether \(t\) is reachable from \(s\) in \(G\), written \(s\reach t\). For example, in \Cref{fig:transmission}\textbf{(a)}, the disk of \(w\) does not contain \(q\), but the oracle answers yes for the query \(\pair{w,q}\), since \(p\) relays the transmission: \(w\to p\to q\).\footnote{We measure space in words of \(\Theta(\log n)\) bits, and a query receives the IDs of its two points.} 

Storing the transitive closure gives constant query time using \(O(n^2)\) bits. For general digraphs, \(\Omega(n^2)\) bits are necessary.\footnote{Consider the bipartite digraphs with \(n/2\) vertices on each side and arcs only from the left side to the right side. Each of them is its own transitive closure, so an oracle must distinguish all \(2^{n^2/4}\) of them, which requires \(\Omega(n^2)\) bits.} Therefore, reachability oracles have been studied for restricted classes of digraphs. For planar digraphs, Thorup~\cite{thorup2004compact} obtained \(O(n\log n)\) space and constant query time, which was later improved to linear space by Holm, Rotenberg, and Thorup~\cite{holm2015planar}.

For transmission graphs, Kaplan, Mulzer, Roditty, and Seiferth~\cite{kaplan2020reachability} gave an oracle with \(O(\Psi^3n^{3/2})\) space and \(O(\Psi^3\sqrt n)\) query time, where the \emph{radius ratio} \(\Psi\) is the ratio of the largest to the smallest radius. For arbitrary radii, An and Oh~\cite{an2022reachability} gave an oracle with \(O(n^{5/3})\) space and \(O(n^{2/3})\) query time. De Berg~\cite{deberg2023note} improved this to \(O(n^{3/2})\) space and \(O(\sqrt n)\) query time.
Thus, for arbitrary radii, every known oracle with truly subquadratic\footnote{That is, \(O(n^{2-\gamma})\) space for some constant \(\gamma>0\).} space has query time polynomial in \(n\), and constant query time is known only with the quadratic space of the transitive closure. This raises the following natural question.

\begin{question}\label{q:oracle}
Is there a reachability oracle for transmission graphs that uses truly subquadratic space and answers queries in constant time?
\end{question}

We answer \Cref{q:oracle} in the affirmative.

\begin{restatable}[Reachability oracle]{theorem}{reachabilityoracle}\label{thm:oracle}
For every fixed \(\eps>0\), there is a reachability oracle for transmission graphs that uses \(O_\eps(n^{3/2+\eps})\) space and answers queries in \(O(1+\log(1+1/\eps))\) worst-case time. The oracle can be constructed in \(O_\eps(n^{15/8})\) expected time.
\end{restatable}

In our oracle, the space is within a factor \(n^\eps\) of the space of de Berg's oracle~\cite{deberg2023note}, while the query time is reduced from \(O(\sqrt n)\) to a constant.
If we allow \(O(\log\log n)\) query time, the same oracle uses \(O(n^{3/2}(\log\log n)^3)\) space, which is within a factor \((\log\log n)^3\) of the space of de Berg~\cite{deberg2023note} (\Cref{cor:loglog}).%
\footnote{Combined with a structure of de Berg~\cite[Theorem~10]{deberg2023note}, which reduces a query to an arbitrary target point in the plane to at most six queries to points in \(O(\log^2 n)\) time using \(O(n\log n)\) additional space, \Cref{thm:oracle} also answers reachability to arbitrary points in \(O(\log^2 n)\) time.}
\Cref{tab:bounds} compares the bounds.

Our main tool is a bound on the VC dimension of reachability (\Cref{thm:vc}), which we state in \Cref{sec:intro-vc}.

\begin{table}[t]
    \centering
    \caption{Exact reachability oracles for arbitrary transmission radii.}
    \label{tab:bounds}
    \begin{tabular}{@{}lccc@{}}
        \toprule
        Reference & Space & Query time & Construction time \\
        \midrule
        \cite{an2022reachability} & \(O(n^{5/3})\) & \(O(n^{2/3})\) & \(O(n^{5/3})\) \\
        \cite{deberg2023note} & \(O(n^{3/2})\) & \(O(\sqrt n)\) & \(O(n^{3/2})\) \\
        \Cref{thm:oracle} & \(O_\eps(n^{3/2+\eps})\) & \(O(1+\log(1+1/\eps))\) & \(O_\eps(n^{15/8})\) expected \\
        \Cref{cor:loglog} & \(O(n^{3/2}(\log\log n)^3)\) & \(O(\log\log n)\) & \(O(n^{15/8}(\log\log n)^3)\) expected \\
        \bottomrule
    \end{tabular}
\end{table}

\subsection{The VC Dimension of Reachability}\label{sec:intro-vc}
All our reachability results use one geometric fact: if two directed paths in a transmission graph cross in the plane, then the source of one of them reaches the target of the other (\Cref{lem:crossing}).
Together with the strong Hanani--Tutte theorem~\cite{fulek2017unified}, which says that a graph with a drawing in which every two independent edges cross an even number of times is planar, this bounds the VC dimension of reachability.
A vertex set \(Z\) is \emph{shattered} if every subset of \(Z\) is the set of vertices of \(Z\) reached from some vertex.
The \emph{VC dimension} is the largest size of a shattered set.

\begin{restatable}[VC dimension of reachability]{theorem}{vcdimension}\label{thm:vc}
In every transmission graph, the sets of vertices reachable from a vertex have VC dimension at most four, and so do the sets of vertices that reach a vertex.
\end{restatable}

The bound of four is tight for the sets of vertices reachable from a vertex (\Cref{prop:vc-tight}).
Even though the reachability of a transmission graph cannot always be represented by a planar digraph (\Cref{sec:intro-planar}), it has bounded VC dimension.

Chang, Gao, and Le~\cite{chang2024diameter} used a similar \(K_5\) argument for balls in undirected pseudo-disk intersection graphs.
There, two crossing paths connect all four of their endpoints.
In a transmission graph, two crossing paths from \(s\) to \(t\) and from \(s'\) to \(t'\) give only one of \(s\reach t'\) and \(s'\reach t\) (\Cref{lem:crossing}), and one of them is enough for the \(K_5\) argument. 
By the Sauer--Shelah lemma~\cite{sauer1972density,shelah1972combinatorial}, the sets of vertices reachable from a vertex meet any vertex set \(Z\) in only \(O(|Z|^4)\) distinct subsets, instead of up to \(2^{|Z|}\). 
The VC bound alone gives an oracle with \(O(n^{9/5})\) space.
To reach \(n^{3/2+\eps}\) we combine it with a division of the plane into regions, such that the vertices that can enter a region from outside form few bidirected cliques and transitive paths (\Cref{sec:overview}).

\subsection{Approximate Distance Oracles}

An \emph{approximate distance oracle} of \emph{stretch} \(\theta\) for a distance \(d\) in \(G\) preprocesses \(P\) and its radii into a data structure that, given \(s,t\in P\), returns a value in \([d(s,t),\theta\, d(s,t)]\) if \(t\) is reachable from \(s\), and \(\infty\) otherwise.
Such an oracle also decides reachability, so it is at least as hard to obtain as a reachability oracle.

We study two distances in transmission graphs. The standard one is the \emph{weighted distance} \(d_{\rm len}(s,t)\), the minimum total length of a path from \(s\) to \(t\), where each arc has its Euclidean length. Its unweighted version is the \emph{hop distance} \(d_{\rm hop}(s,t)\), the minimum number of arcs on such a path.
The \emph{aspect ratio} \(\Phi\) of \(P\) is the ratio of the largest to the smallest distance between two points of \(P\).

For unit disk graphs, approximate distance oracles for the weighted distance with near-linear space are known~\cite{gao2005wspd,chan2019unitdisk,wang2020unitdisk}. For the weighted distance in transmission graphs, no approximate distance oracle with truly subquadratic space and sublinear query time is known. The best known approach is to run Dijkstra's algorithm on the linear-size \((1+\eps)\)-spanner of An and Oh~\cite[Theorem~5]{an2022reachability}, which gives stretch \(1+\eps\) with linear space but \(O_\eps(n\log n)\) query time.

\begin{question}\label{q:distance}
Is there an approximate distance oracle of constant stretch for the weighted distance in transmission graphs of polynomial aspect ratio that uses truly subquadratic space and truly sublinear query time?
\end{question}

We answer \Cref{q:distance} in the affirmative, with stretch \(1+\eps\).
\begin{restatable}[Weighted-distance oracle]{theorem}{lengthdistance}\label{thm:length-distance}
For every fixed \(0<\eps\le1\), there is an oracle of stretch \(1+\eps\) for \(d_{\rm len}\) in transmission graphs of aspect ratio \(\Phi\) that uses \(O_\eps(n^{5/3}\log(n\Phi))\) space and answers queries in \(O_\eps(n^{1/3}(1+\log\log(n\Phi)))\) worst-case time. It can be constructed in \(O_\eps(n^{7/3}\log(n\Phi))\) expected time.
\end{restatable}

For polynomial \(\Phi\), \Cref{thm:length-distance} gives \(O_\eps(n^{5/3}\log n)\) space and \(O_\eps(n^{1/3}\log\log n)\) query time. This is the first approximate distance oracle for the weighted distance in transmission graphs with truly subquadratic space and sublinear query time.

For the hop distance, de Berg~\cite[Theorem~8]{deberg2023note} gave an oracle that returns a value between \(d_{\rm hop}(s,t)\) and \((1+\eps)d_{\rm hop}(s,t)+1\), using \(O(\eps^{-1}n^{3/2}\log n)\) space and \(O(\eps^{-1}\sqrt n\log n)\) query time. We obtain the same distance guarantee with \(O_\eps(n^{5/3})\) space and \(O_\eps(n^{1/3})\) query time. We also obtain stretch \(4/3\) within these bounds.

\begin{restatable}[Hop-distance oracle]{theorem}{hopdistance}\label{thm:hop-distance}
For every fixed \(0<\eps\le1\), there is an oracle for transmission graphs that uses \(O_\eps(n^{5/3})\) space, answers queries in \(O_\eps(n^{1/3})\) worst-case time, and returns an integer between \(d_{\rm hop}(s,t)\) and \((1+\eps)d_{\rm hop}(s,t)+1\) for reachable pairs, and \(\infty\) otherwise. There is also an oracle of stretch \(4/3\) that uses \(O(n^{5/3})\) space and answers queries in \(O(n^{1/3})\) worst-case time. The expected construction times are \(O_\eps(n^{5/3}\log^5 n)\) and \(O(n^{5/3}\log^5 n)\), respectively.
\end{restatable}

The construction time of the hop-distance oracles is linear in their space up to polylogarithmic factors, whereas the oracle of de Berg~\cite[Theorem~8]{deberg2023note} is constructed in time \(n^\omega/\eps\) up to polylogarithmic factors.\footnote{\(\omega\) is the matrix multiplication exponent.}

We leave open whether either distance can be approximated within constant stretch using truly subquadratic space and constant query time, which would extend \Cref{thm:oracle} from reachability to distances.

\subsection{Planar Representations}\label{sec:intro-planar}

For \(\Psi<\sqrt3\), Kaplan et al.~\cite{kaplan2020reachability} also gave an oracle with \(O(n)\) space and constant query time. They obtain it through a \emph{planar representation}: a planar digraph \(D\) with \(P\subseteq V(D)\) such that \(p\reach_D q\) if and only if \(p\reach_G q\), for all \(p,q\in P\). Their planar digraph has \(O(n)\) vertices, and the planar oracle of Holm, Rotenberg, and Thorup~\cite{holm2015planar} completes the construction. The same holds for ratio exactly \(\sqrt3\), since increasing all radii by a small amount changes no arc and lowers the ratio below \(\sqrt3\). A planar representation may use vertices outside \(P\), so a transmission graph that is not planar can still have one. For example, the transmission graph of \Cref{fig:transmission}\textbf{(b)} contains \(K_5\), but the star of \Cref{fig:transmission}\textbf{(c)} represents its reachability. Kaplan et al.~\cite[Section~5]{kaplan2020reachability} asked whether the bound \(\sqrt3\) is tight.

\begin{question}\label{q:planar}
Is \(\sqrt3\) the largest radius ratio for which every transmission graph has a planar representation?
\end{question}

We answer \Cref{q:planar} in the affirmative, for planar digraphs of any size.

\begin{restatable}[Planar-representation threshold]{theorem}{planarthreshold}\label{thm:planar-threshold}
For every \(L>\sqrt3\), there is a transmission graph with radii in \(\{1,L\}\) that has no planar representation.
\end{restatable}

Beyond \(\sqrt3\), the planarization of Kaplan et al.~\cite{kaplan2020reachability} can fail, but only at crossings of a special kind. Two crossing arcs \(a\to b\) and \(c\to d\) are \emph{safe} if \(a\) reaches \(d\) and \(c\) reaches \(b\) within the subgraph induced by \(a,b,c,d\). Kaplan et al.~\cite[Lemma~4.5]{kaplan2020reachability} show that for radius ratio below \(\sqrt3\) all crossing pairs are safe, and their planarization uses only this property.
We show that few unsafe pairs cost only additional space, for any radius ratio: if \(\kappa\) vertices contain an endpoint of every unsafe pair, then \(O(\kappa^8)\) additional space suffices.

\begin{restatable}[Few unsafe crossings]{theorem}{unsafecrossings}\label{thm:unsafe}
Let \(P\) have no three collinear points, and let \(\kappa\) be the smallest size of a vertex set containing an endpoint of every unsafe pair of arcs. Then there is a reachability oracle with \(O(n\log n+\kappa^8)\) space and \(O(\log n)\) query time, which can be constructed in polynomial time. If the radius ratio is at most a constant \(C\), the oracle uses \(O_C(n+\kappa^8)\) space and constant query time.
\end{restatable}

The same idea handles a few points with arbitrary radii.

\begin{restatable}[Few outliers]{corollary}{outliers}\label{cor:outliers}
If all but \(h\) points of \(P\) have radii within a ratio below \(\sqrt3\) of each other, then there is a reachability oracle with \(O(n+h^8)\) space and constant query time, which can be constructed in polynomial time.
\end{restatable}

In particular, linear space and constant query time hold whenever \(h=O(n^{1/8})\), however large the radii of these \(h\) points are.

\subsection{Related Work}

Set systems of low VC dimension have been used for distance and diameter computations in planar, minor-free, and bounded VC-dimension graphs~\cite{li2019planar,ducoffe2022diameter,le2024vc,karczmarz2025subquadratic,chan2025diameter,zheng2026realweighted}.
Reachability oracles and labeling schemes have been studied for general, planar, and minor-free digraphs~\cite{kameda1975vector,CohenHKZ03,boneh2025optimal}.
Distance oracles have been studied extensively for general graphs~\cite{DBLP:journals/jacm/ThorupZ05,DBLP:journals/talg/BaswanaS06,DBLP:conf/focs/SommerVY09,DBLP:conf/soda/AgarwalG13,DBLP:conf/soda/Wulff-Nilsen13,DBLP:conf/stoc/Chechik14,DBLP:conf/stoc/Chechik15,PatrascuR14,ElkinP16,RodittyT23,KadriaR25new,KadriaR25faster,KadriaR26pivot,ChechikKLRlevels},
for planar graphs~\cite{cohen2017fast,gawrychowski2018better,chan2019faster,le2022optimal,charalampopoulos2023almost,DBLP:conf/soda/Le23}, for minor-free graphs~\cite{abraham2006object,kawarabayashi2011linear}, and for geometric graphs~\cite{gudmundsson2008oracles}. Other results on disk graphs, unit disk graphs, and transmission graphs include~\cite{furer2007spanners,chan2017apsp,kaplan2018routing,DBLP:conf/isaac/MulzerW20,klost2023sssp,baumann2024dynamic,kaplan2024insertion}.

\subsection{Organization}
\Cref{sec:prelims} gives the preliminaries, and \Cref{sec:overview} gives a technical overview.
\Cref{sec:traces} proves \Cref{thm:vc}.
The appendix contains the tightness of the bound in \Cref{thm:vc} (\Cref{sec:vc-tight}), the proof of \Cref{thm:oracle} (\Cref{sec:oracle}), the construction of the divisions and their covers (\Cref{sec:division}), the subquadratic construction of the reachability oracle (\Cref{sec:preprocessing}), the proof of \Cref{thm:planar-threshold} (\Cref{sec:planar}), the proofs of \Cref{thm:unsafe} and \Cref{cor:outliers} (\Cref{sec:unsafe}), and the distance oracles (\Cref{sec:distance}).

\section{Preliminaries}\label{sec:prelims}
For each \(p\in P\), the closed \emph{transmission disk} \(D_p\) is centered at \(p\) and has radius \(\rho_p\). Equivalently, \(p\to q\) is an arc of \(G\) if and only if \(q\in D_p\) (\Cref{fig:transmission}). We represent each arc \(p\to q\) by the segment \(pq\). Every vertex-induced subgraph of \(G\) is the transmission graph of the corresponding subset of \(P\), with its original radii.
We use the real RAM. The constructions also use the floor function, random reals in \([0,1]\), and constant-time operations on quadtree cells.

For a digraph \(H\) and vertices \(p,q\in V(H)\), we write \(p\reach_H q\) if there is a directed path from \(p\) to \(q\) in \(H\).
A set of vertices of a digraph is a \emph{bidirected clique} if there is an arc in each direction between every two of its vertices.
A sequence \(p_1,\ldots,p_h\) of vertices is a \emph{transitive path} if \(p_i\to p_j\) is an arc for all \(i<j\).
Let \(R^{\mathrm{out}}_H(p)=\{q\in V(H):p\reach_H q\}\) and \(R^{\mathrm{in}}_H(p)=\{q\in V(H):q\reach_H p\}\).
For a set \(S\) and \(Z\subseteq V(H)\), the \emph{trace} of \(S\) on \(Z\) is \(S\cap Z\).
A family of sets \emph{shatters} \(Z\) if its traces on \(Z\) are all \(2^{|Z|}\) subsets of \(Z\). Its \emph{VC dimension} is the largest size of a shattered set.
Our oracles group the sources by their traces on small vertex sets. The following lemma bounds the number of distinct traces in terms of the VC dimension.

\begin{lemma}[{Sauer--Shelah lemma~\cite{sauer1972density,shelah1972combinatorial}}]\label{lem:sauer-shelah}
If a family of sets has VC dimension at most \(d\), then for every finite set \(Z\), there are at most \(\sum_{j=0}^{d}\binom{|Z|}{j}\) distinct sets \(S\cap Z\) with \(S\) in the family.
\end{lemma}

To bound the VC dimension, we draw a nonplanar graph along paths of a transmission graph, and derive a contradiction from the following planarity criterion. A \emph{drawing} of a graph maps its vertices to distinct points in the plane and its edges to simple curves joining their endpoints that pass through no other vertex. Two edges are \emph{independent} if they have no common endpoint. A drawing is in \emph{general position} if any two edges have finitely many common points, each of which is a common endpoint or a proper crossing, and no three edges pass through a common crossing.

\begin{lemma}[{Strong Hanani--Tutte theorem~\cite[Theorem~1.1]{fulek2017unified}}]\label{lem:hanani-tutte}
If a graph has a drawing in general position in which every two independent edges cross an even number of times, then the graph is planar.
\end{lemma}

A small perturbation keeps independent edges disjoint, so we assume that drawings are in general position.

\section{Technical Overview}\label{sec:overview}
Our reachability results rest on the crossing paths lemma and the VC-dimension bound, which we explain first.
We then develop the reachability oracle, the distance oracles, and the results on planar representations.

\paragraph{The crossing paths lemma and VC dimension.}
Recall that \(R^{\mathrm{out}}_G(p)\) is the set of vertices reachable from \(p\). The trace of \(R^{\mathrm{out}}_G(p)\) on a vertex set \(Z\) is \(R^{\mathrm{out}}_G(p)\cap Z\), i.e., the vertices of \(Z\) that \(p\) reaches.
The crossing paths lemma (\Cref{lem:crossing}) states that if a path from \(s\) to \(t\) and a path from \(s'\) to \(t'\) meet in the plane, then \(s\reach t'\) or \(s'\reach t\).
To see this, let \(a\to b\) and \(c\to d\) be arcs of the two paths whose segments cross at a point \(x\) (\Cref{fig:crossing}), and suppose that \(|xd|\le|xb|\).
Then \(|ad|\le|ax|+|xd|\le|ax|+|xb|=|ab|\), so \(a\to d\) is an arc and \(s\reach a\to d\reach t'\).
Otherwise, \(c\to b\) is an arc in the same way, and \(s'\reach c\to b\reach t\).

We use the crossing paths lemma to show that the family \(\{R^{\mathrm{out}}_G(p):p\in P\}\), with one set per source, has VC dimension at most four (\Cref{thm:vc}).
Suppose that the family shatters five vertices \(t_1,\ldots,t_5\), that is, every subset of them is a trace.
Then for every pair \(\{i,j\}\), some source \(s_{ij}\) reaches \(t_i\) and \(t_j\) and no other \(t_\ell\).
We draw the edge \(ij\) of \(K_5\) as a curve (\Cref{fig:k5}) from \(t_i\) to \(t_j\) along paths from \(s_{ij}\) to \(t_i\) and to \(t_j\).
Two edges \(ij\) and \(ab\) without a common endpoint are drawn disjointly, since otherwise, by the crossing paths lemma, \(s_{ij}\) reaches \(t_a\) or \(t_b\), or \(s_{ab}\) reaches \(t_i\) or \(t_j\), contrary to the choice of \(s_{ij}\) and \(s_{ab}\).
The strong Hanani--Tutte theorem (\Cref{lem:hanani-tutte}) implies that a graph with such a drawing is planar.
But \(K_5\) is not planar, so no five vertices are shattered.
The same argument bounds the VC dimension of the family of sets of vertices that reach a fixed vertex.

\begin{figure}[t]
    \centering
    \begin{tikzpicture}[x=0.5cm,y=0.5cm,
        ptr/.style={-{Stealth[length=1.8mm]},semithick,gray}]
        \colorlet{ca}{green!50!black}
        \colorlet{cb}{orange!85!black}
        \colorlet{cc}{red!70!black}
        \fill[blue!6] (2,0) rectangle (4,4);
        \foreach \y/\c in {3.5/ca,3/cb,2.5/ca,2/cc,1.5/cb,1/ca,0.5/cc,0/cb}
            \fill[\c!55] (2.1,\y+0.08) rectangle (3.9,\y+0.42);
        \draw[gray] (2,0) -- (2,4) (4,0) -- (4,4) (6,0) -- (6,4);
        \draw[semithick] (0,0) rectangle (8,4);
        \draw[blue!70!black,thick] (2,0) rectangle (4,4);
        \node[rotate=90] at (-0.6,2) {sources};
        \node at (4,4.6) {targets};
        \draw[decorate,decoration={brace,amplitude=3pt,mirror}] (2,-0.15) -- node[below=2pt] {block \(B\)} (4,-0.15);
        \foreach \y/\c in {3/ca,2/cb,1/cc}
            \fill[\c!55] (11,\y+0.08) rectangle (12.8,\y+0.42);
        \draw[semithick] (11,0.9) rectangle (12.8,3.6);
        \node[align=center] at (11.9,4.4) {rows of \(B\)};
        \draw[ptr] (8.2,3.75) -- (10.9,3.25);
        \draw[ptr] (8.2,3.25) -- (10.9,2.25);
        \draw[ptr] (8.2,2.25) -- (10.9,1.25);
    \end{tikzpicture}
    \caption{Blocks of \(b\) targets. Sources with the same trace on a block \(B\) (same color) point to one stored row of \(B\).}
    \label{fig:blocks}
\end{figure}
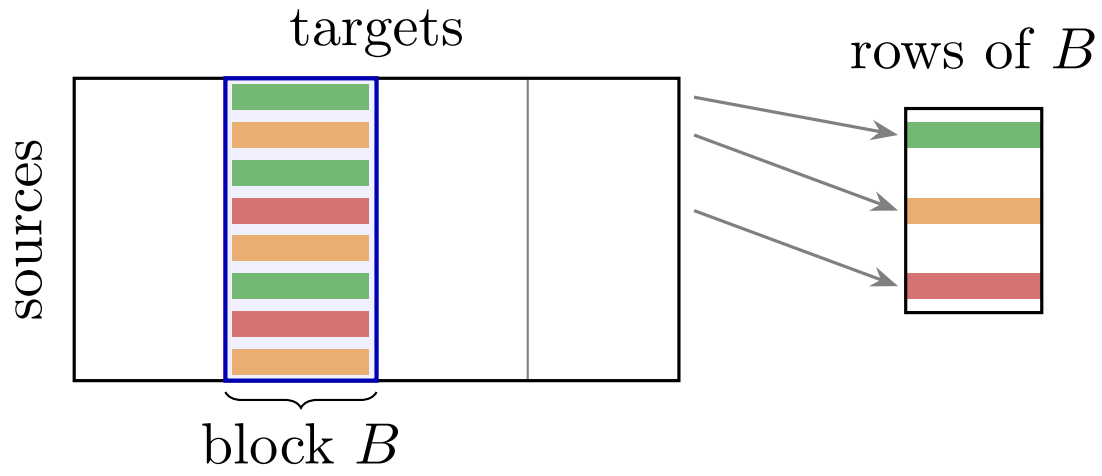

\paragraph{Warm-up: traces on blocks.}
Standard trace compression~\cite{ducoffe2022diameter,le2024vc,karczmarz2025subquadratic}, together with \Cref{thm:vc} and the Sauer--Shelah lemma (\Cref{lem:sauer-shelah}), gives an oracle with \(O(n^{9/5})\) space and constant query time.
It partitions the targets into \emph{blocks} of \(b\) targets (\Cref{fig:blocks}) and stores one row of answers per distinct trace on a block.
The pointers of the sources take \(n\cdot n/b\) space, and the \(O(b^4)\) rows of every block take \(O(nb^4)\) space in total, so \(b=n^{1/5}\) balances the two terms.

The bottleneck is the number of rows, \(O(b^4)\) per block.
To store fewer rows, we would like to take the traces on a small set of vertices that every path into the block passes through, instead of on the block itself.
For this, we borrow an idea from planar digraphs.
If the graph were planar, we could use the regions of an \(r\)-division~\cite{frederickson1987fast} as blocks.
Every path into a region passes through its \(O(\sqrt r)\) boundary vertices.
So the trace of a source on these vertices determines its answers for the whole region.
This leaves \(O(r^2)\) rows instead of \(O(r^4)\).
We wish to use regions of the plane as blocks in the same way, but transmission graphs have no small separators. A line can be crossed by quadratically many arcs. The tails of the arcs that enter a square can be almost all vertices of the graph.
We overcome this obstacle in three steps: a few groups of tails with a simple structure suffice, they cover every square except for its small disks, and few squares have many small disks.

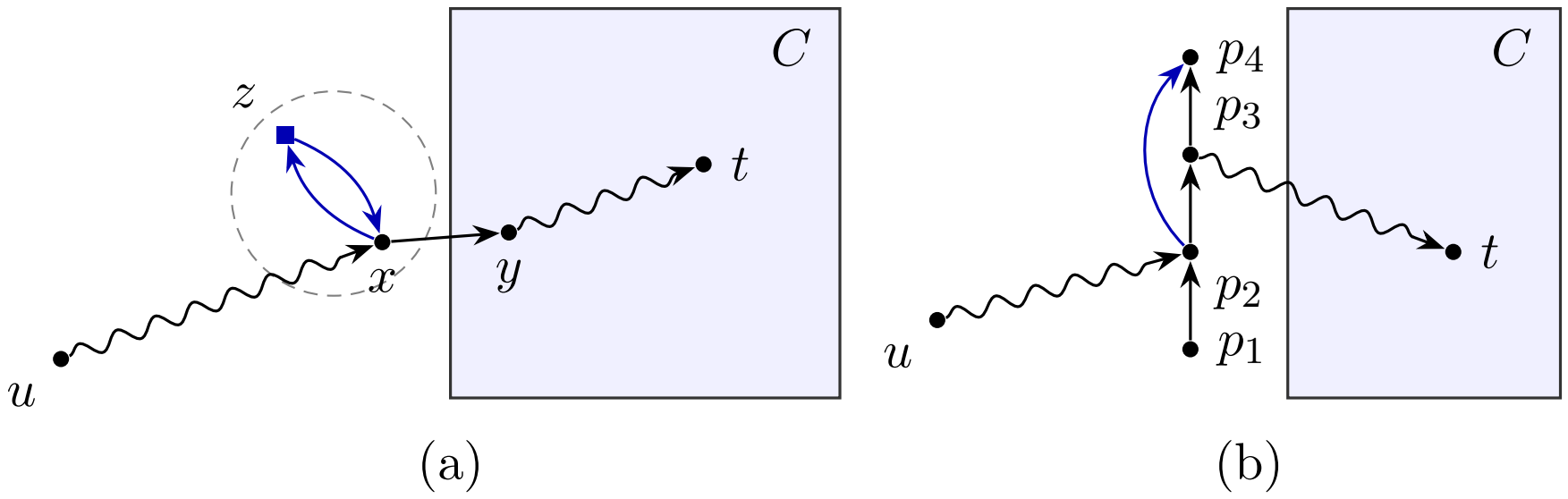
\begin{figure}[t]
    \centering
    \begin{tikzpicture}[x=0.72cm,y=0.72cm,
        pt/.style={circle,fill=black,inner sep=1.2pt},
        portal/.style={rectangle,fill=blue!70!black,inner sep=1.8pt},
        arc/.style={-{Stealth[length=2mm]},semithick},
        walk/.style={-{Stealth[length=2mm]},semithick,decorate,decoration={snake,amplitude=0.6mm,segment length=3mm,post length=1.5mm}}]
        \fill[blue!6] (3,0) rectangle (7,4);
        \draw[black!80,semithick] (3,0) rectangle (7,4);
        \node at (6.5,3.6) {\(C\)};
        \draw[gray,densely dashed] (1.8,2.1) circle[radius=1.05];
        \node[pt,label=below left:{\(u\)}] (u) at (-1,0.4) {};
        \node[pt,label=below:{\(x\)}] (x) at (2.3,1.6) {};
        \node[portal,label=above left:{\(z\)}] (z) at (1.3,2.7) {};
        \node[pt,label=below:{\(y\)}] (y) at (3.6,1.7) {};
        \node[pt,label=right:{\(t\)}] (t) at (5.6,2.4) {};
        \draw[walk] (u) -- (x);
        \draw[arc] (x) -- (y);
        \draw[walk] (y) -- (t);
        \draw[arc,blue!70!black] (x) to[bend left=25] (z);
        \draw[arc,blue!70!black] (z) to[bend left=25] (x);
        \node at (3,-0.7) {(a)};
        \begin{scope}[shift={(9,0)}]
            \fill[blue!6] (2.6,0) rectangle (5.4,4);
            \draw[black!80,semithick] (2.6,0) rectangle (5.4,4);
            \node at (4.9,3.6) {\(C\)};
            \foreach \i/\y/\pos in {1/0.5/right,2/1.5/below right,3/2.5/above right,4/3.5/right} {
                \node[pt,label=\pos:{\(p_{\i}\)}] (p\i) at (1.6,\y) {};
            }
            \foreach \i/\j in {1/2,2/3,3/4} \draw[arc] (p\i) -- (p\j);
            \draw[arc,blue!70!black] (p2) to[bend left=45] (p4);
            \node[pt,label=below left:{\(u\)}] (u2) at (-1,0.8) {};
            \node[pt,label=right:{\(t\)}] (t2) at (4.3,1.5) {};
            \draw[walk] (u2) -- (p2);
            \draw[walk] (p3) -- (t2);
            \node at (2.2,-0.7) {(b)};
        \end{scope}
    \end{tikzpicture}
    \caption{(a) An entering arc \(x\to y\). The tail \(x\) lies in a clique (dashed) whose portal \(z\) reaches \(t\) and is reached from \(u\). (b) A transitive path \(\Pi\) with \(\alpha_\Pi(u)=2\le\beta_\Pi(t)=3\). Every vertex has an arc to all later ones (one long arc shown).}
    \label{fig:portal}
\end{figure}

\paragraph{Paths and cliques instead of a boundary.}
Let \(C\) be a region of the plane with \(O(r)\) points, as defined below. Consider a path from a source \(s\notin C\) to a target \(t\in C\). The path has an \emph{entering arc} \(x\to y\) with \(x\notin C\) and \(y\in C\) (\Cref{fig:portal}\textbf{(a)}). The segment \(xy\) lies in the disk \(D_x\), so \(D_x\) meets the boundary of \(C\). There can be many such tails \(x\). We partition them into a few groups of two kinds, bidirected cliques and transitive paths.

The vertices of a bidirected clique all reach each other. So for reachability, it suffices to consider any one of them. We fix one vertex of each clique, its \emph{portal}, which represents the reachability of the whole clique.

Unlike a clique, a transitive path \(p_1,\ldots,p_h\) cannot be represented by one vertex, since \(s\) may reach \(p_5\) but not \(p_2\). Instead, it is handled by a single comparison. Let \(\alpha(s)\) be the first index of a path vertex that \(s\) reaches, and let \(\beta(t)\) be the last index of a path vertex that reaches \(t\). Every path vertex has an arc to all later ones. So \(s\) reaches \(t\) through the path if and only if \(\alpha(s)\le\beta(t)\) (\Cref{fig:portal}\textbf{(b)}).

Suppose that the vertices whose disks meet the boundary of \(C\) can be partitioned into \(O(1)\) transitive paths and \(O(\sqrt r)\) bidirected cliques. We call such a partition a \emph{cover} of \(C\). For each transitive path, we store \(\alpha(s)\) for every source \(s\) and \(\beta(t)\) for every target \(t\in C\). A query with target \(t\in C\) first performs these \(O(1)\) comparisons. If all of them fail, no path from \(s\) to \(t\) uses a vertex of the transitive paths. So we delete these vertices when we construct the tables of \(C\), and compute the tables in the remaining graph.

The remaining graph is an induced subgraph of \(G\), and hence again a transmission graph. In it, the tail of every entering arc lies in a clique. So \(s\) reaches \(t\) if and only if some portal reachable from \(s\) reaches \(t\). Hence two sources outside \(C\) with the same trace on the \(O(\sqrt r)\) portals have the same answers for all targets in \(C\) (\Cref{fig:reduction}). By \Cref{thm:vc}, applied to the remaining graph, there are \(O((\sqrt r)^4)=O(r^2)\) such traces. We choose one \emph{representative} source for each trace, and every source outside \(C\) is replaced by the representative of its trace. The \(O(r)\) sources in \(C\) represent themselves.
Thus \(O(r^2)\) sources suffice for the targets in \(C\), instead of \(n\) (\Cref{lem:source-reduction}).
Since the remaining graph is again a transmission graph and the representatives are among its vertices, the reduction can be repeated inside it.

\paragraph{Covering the disks on a boundary.}
It remains to find regions with \(O(r)\) points and small covers. A \emph{region} is a square of a quadtree, possibly with a smaller square of the quadtree removed as a hole. Fix a side of length \(\ell\) of such a square. We group the disks that meet it by their radius (\Cref{fig:cover}).
\begin{itemize}
    \item Radius at least \(\ell\). As in An and Oh~\cite{an2022reachability}, a constant number of grid points near the side stab these disks, and the centers in six cones around each stabbing point, sorted by decreasing radius, form \(O(1)\) transitive paths.
    \item Radius in \([a,2a)\), where \(\ell/\sqrt r\le a<\ell\). The centers lie within distance \(2a\) of the side, and \(O(\ell/a)\) cells of diameter less than \(a\) cover this strip. Two centers in the same cell are at distance less than \(a\), which is less than both radii. So the vertices in one cell form a bidirected clique. Summing \(O(\ell/a)\) over the dyadic values of \(a\) gives \(O(\sqrt r)\) cliques.
    \item Radius below \(\ell/\sqrt r\). Grouping these disks by cells would need too many cells.
Instead, each of them forms its own singleton clique, and a square that is not bad (defined below) has at most \(\sqrt r\) of them on its boundary.
\end{itemize}
Thus the large and medium disks have a small cover for every square. Only the small disks depend on the choice of the regions. The threshold \(\ell/\sqrt r\) balances the two remaining classes. With a threshold \(\ell/\lambda\) instead, the medium disks give \(O(\lambda)\) cliques, and the argument of the paragraph ``Choosing the regions'', with \(\sqrt r\) replaced by \(\lambda\), gives \(O(n/\lambda^2)\) squares with more than \(\lambda\) small disks. We can afford at most \(O(n/r)\) such squares.
So \(\lambda=\sqrt r\), and each region has \(O(\sqrt r)\) portals.

\paragraph{Choosing the regions.}
A square of side \(\ell\) is \emph{bad} if its boundary meets more than \(\sqrt r\) disks of radius below \(\ell/\sqrt r\). 
A fixed square may be bad, so we shift the quadtree randomly.
Then a disk of radius \(\rho\) meets a grid line of spacing \(\ell\) with probability \(O(\rho/\ell)\) (\Cref{fig:shift}). The disk counts as small for the spacings \(\ell>\rho\sqrt r\).
Summing over these spacings shows that, in expectation, a disk meets the boundaries of \(O(1/\sqrt r)\) squares in which it counts as small. Each bad square accounts for more than \(\sqrt r\) of these incidences.
So there are \(O(n/r)\) bad squares in expectation.

We first partition the points into \(O(n/r)\) regions with \(O(r)\) points each, by counting points bottom-up in the quadtree (\Cref{sec:division}).
Next, while some region has a bad outer square or a bad hole, we split this region (\Cref{fig:repair}). Each bad square is repaired at most once as an outer square and at most once as a hole. If a shift needs more than \(O(n/r)\) repairs, we resample it.
An accepted shift gives \(O(n/r)\) regions with no bad outer square or hole.
Each of them has a cover of \(O(1)\) transitive paths and \(O(\sqrt r)\) bidirected cliques (\Cref{lem:division}).
The construction of the divisions and of the covers is in \Cref{sec:division,sec:cover}.

\paragraph{One division.}
Consider a single division into regions at scale \(r\). For every source and region, we store the representative of the source and its \(O(1)\) values \(\alpha\). This takes \(O(n^2/r)\) space. Every target stores the answers for the \(O(r^2)\) representatives of its region, which takes \(O(nr^2)\) space. A query performs \(O(1)\) comparisons and two lookups. Balancing the two terms at \(r=n^{1/3}\) gives \(O(n^{5/3})\) space. The bottleneck is the term \(nr^2\) of the answer tables.

\paragraph{A hierarchy of divisions.}
To reduce the term \(nr^2\), we do not store answers for the representatives of a region. Instead, we treat them as the sources of the remaining graph and reduce them again, with respect to a smaller region. We first explain two divisions, at scales \(r_1>r_2\). Let \(C_1(t)\) and \(C_2(t)\) be the regions that contain \(t\) at these scales.

A query first applies the reduction of \(C_1(t)\). Let \(H_1\) be the graph that remains after deleting the transitive paths of \(C_1(t)\). If all comparisons fail and both endpoints survive, the query replaces the source by one of the \(O(r_1^2)\) representatives of \(C_1(t)\) in \(H_1\). It then applies the same reduction to \(C_2(t)\) inside \(H_1\). If its comparisons also fail and both endpoints survive, the query replaces the current source by one of the \(O(r_2^2)\) representatives of \(C_2(t)\) in the graph that remains, and reads the stored answer.

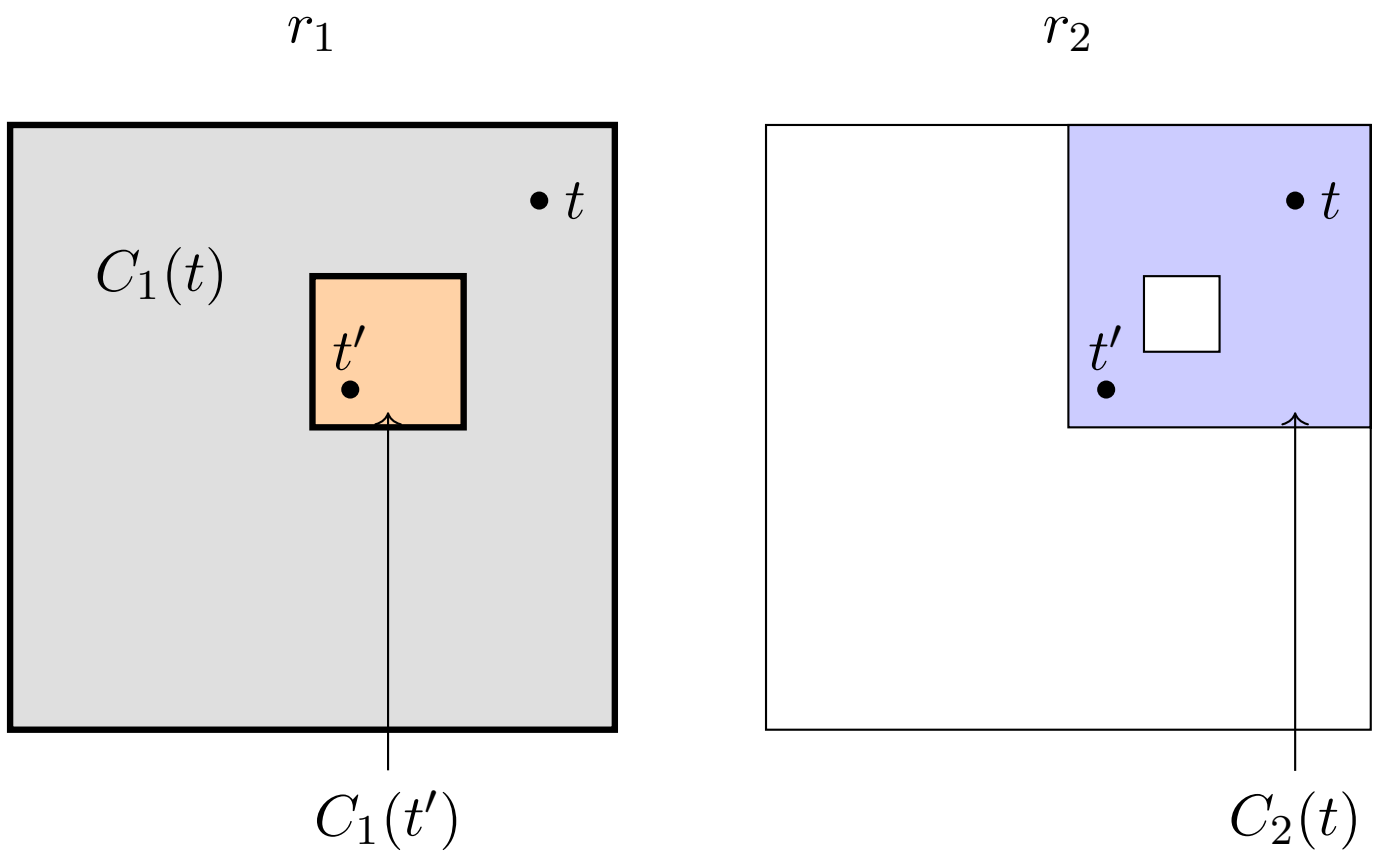
\begin{figure}[t]
    \centering
    \begin{tikzpicture}[x=0.5cm,y=0.5cm]
        \tikzset{pt/.style={circle,fill=black,inner sep=1.2pt}}
        \fill[gray!25] (0,0) rectangle (8,8);
        \fill[orange!35] (4,4) rectangle (6,6);
        \draw[very thick] (0,0) rectangle (8,8) (4,4) rectangle (6,6);
        \node[pt,label={[label distance=-1pt]right:{\(t\)}}] at (7,7) {};
        \node[pt,label={[label distance=-2pt]above:{\(t'\)}}] at (4.5,4.5) {};
        \node at (2,6) {\(C_1(t)\)};
        \node (a) at (5,-1.2) {\(C_1(t')\)};
        \draw[->,thin] (a.north) -- (5,4.2);
        \node at (4,9.2) {\(r_1\)};
        \begin{scope}[xshift=5cm]
            \fill[blue!20] (4,4) rectangle (8,8);
            \fill[white] (5,5) rectangle (6,6);
            \draw[thin] (0,0) rectangle (8,8) (4,4) rectangle (8,8) (5,5) rectangle (6,6);
            \node[pt,label={[label distance=-1pt]right:{\(t\)}}] at (7,7) {};
            \node[pt,label={[label distance=-2pt]above:{\(t'\)}}] at (4.5,4.5) {};
            \node (b) at (7,-1.2) {\(C_2(t)\)};
            \draw[->,thin] (b.north) -- (7,4.2);
            \node at (4,9.2) {\(r_2\)};
        \end{scope}
    \end{tikzpicture}
    \caption{Left: at scale \(r_1\), \(t\) and \(t'\) lie in different regions \(C_1(t)\) (gray, with a hole) and \(C_1(t')\) (orange). Right: at scale \(r_2\), both lie in \(C_2(t)\) (blue, with a hole).}
    \label{fig:scales}
\end{figure}

The second reduction depends on \(H_1\), and hence on \(C_1(t)\). So it is stored once per pair \((C_1(t),C_2(t))\), which we call a \emph{history}. The region \(C_2(t)\) alone does not determine \(C_1(t)\), since regions with holes are not nested. Two targets in the same region at scale \(r_2\) can lie in different regions at scale \(r_1\), and then their first stages can delete different vertices (\Cref{fig:scales}). The defining squares of all divisions belong to one quadtree.
So the smallest of them that contains \(t\) determines both regions of \(t\).
Hence there are only \(O(n/r_2)\) histories (\Cref{lem:histories}).

The space has three terms. Every source stores its representative for each of the \(O(n/r_1)\) regions at scale \(r_1\), which takes \(n^2/r_1\) space. Every history stores the new representative of each of the \(O(r_1^2)\) representatives of the first stage, which takes \((n/r_2)\,r_1^2\) space. Every target stores its answer for each of the \(O(r_2^2)\) representatives of its history, which takes \(nr_2^2\) space. With \(r_1=n^{3/7}\) and \(r_2=n^{2/7}\), all three terms are \(n^{11/7}\), which is less than \(n^{5/3}\).

In general, we use \(k-1\) scales \(r_1>r_2>\cdots>r_{k-1}\), with divisions from one shifted quadtree. At stage \(i\), the query replaces the current source by its representative for \(C_i(t)\), in the graph of the history \((C_1(t),\ldots,C_i(t))\). There are \(O(k^2n/r_i)\) histories at stage \(i\).
At stage 1, each of the \(O(k^2n/r_1)\) histories stores one entry for each of the \(n\) sources.
For \(i\ge2\), each history at stage \(i\) stores one entry for each of the \(O(r_{i-1}^2)\) representatives of the previous stage.
The last stage stores an answer for each target and each of the \(O(r_{k-1}^2)\) representatives of its history. Balancing the stages,
\[
    \frac{n^2}{r_1}=\frac{n}{r_2}\,r_1^2=\cdots=\frac{n}{r_{k-1}}\,r_{k-2}^2=n\,r_{k-1}^2,
\]
gives \(r_i=n^{1/2-(2^i-1)\eta_k}\) with \(\eta_k=1/(2(2^k-1))\), and space \(n^{3/2+\eta_k}\) per stage, up to factors polynomial in \(k\). A query takes constant time per stage. Taking \(k=\max\{2,\lceil\log_2(1+1/(2\eps))\rceil\}\) gives \Cref{thm:oracle}. Taking \(k=\lceil\log_2(1+\log_2 n)\rceil\) makes \(n^{\eta_k}\) constant and gives \Cref{cor:loglog}. There, the factor \((\log\log n)^3\) comes from the \(k\) stages with \(O(k^2n/r_i)\) histories each.

We leave open whether \(O(r^{2-\delta})\) representatives per region suffice for some fixed \(\delta>0\) (end of \Cref{sec:traces}).
This would lower the exponent \(3/2\).
With \(O(r^{3/2})\) representatives, a single division would already give \(O(n^{8/5})\) space.

\paragraph{From reachability to distances.}
We now turn to the approximate distance oracles of \Cref{thm:length-distance,thm:hop-distance}. Here the reduction to representatives fails. It replaces a source by another source with the same trace, which preserves reachability but not distances.
For example, take equally spaced points \(p_0,\ldots,p_m\) on a line, with spacing and radii equal to one. Then \(p_0\) and \(p_{m-1}\) reach the same vertices, but their distances to \(p_m\) are \(m\) and \(1\). Thus neither the warm-up nor the hierarchy extends to distances, since both store one row per trace.

The covers, however, do extend. A shortest path from a source outside a region \(C\) to a target in \(C\) still has an entering arc whose tail lies in a group of the cover of \(C\). So we use a single division at scale \(r\). Instead of representatives, we store distances to and from the groups of each cover.

Each region stores distances between its own vertices, which takes \(O(nr)\) space in total. For the hop distance, these are distances in the subgraph induced by the region. A shortest path that leaves the region and returns is handled through the cover, like a path from outside. For the weighted distance, these are distances in the linear-size \((1+\eps)\)-spanner \(H\) of An and Oh~\cite{an2022reachability}, and the query returns them directly. For each of the \(O(\sqrt r)\) groups in each of the \(O(n/r)\) covers, every source stores its distance to the group, and every target in the region stores its distance from the group. This takes \(O(n^2/\sqrt r)\) space. A query combines these values over the \(O(\sqrt r)\) groups of the region of \(t\). With \(r=n^{2/3}\), this gives \(O(n^{5/3})\) space and \(O(n^{1/3})\) query time, up to the factors from the scales and budgets described next.

For the weighted distance, we order each clique of a cover arbitrarily, so that the cover consists of \(O(\sqrt r)\) transitive paths. On a transitive path, a vertex \(x\) has an arc to every later vertex \(y\), but this arc can be long. So the distances from \(s\) to \(x\) and from \(y\) to \(t\) do not suffice to approximate \(d_{\rm len}(s,t)\). We use distances in the spanner \(H\) and fix a scale \(D\) with \(D/2<d_H(s,t)\le D\). We require \(x\) and \(y\) to lie in the same grid cell of side \(\gamma=\Theta(\eps D)\). Then the arc \(x\to y\) has length \(O(\eps D)\), which is an \(O(\eps)\) fraction of \(d_H(s,t)\), since \(D<2d_H(s,t)\). Such a cell is within distance \(D\) of both \(s\) and \(t\).

We round distances up to \emph{budgets}, the multiples of \(\gamma\) up to \(\lceil D/\gamma\rceil\gamma\). For each cell within distance \(D\) of \(s\) and each budget, the source stores the first index of a vertex \(x\) in the cell with \(d_H(s,x)\) at most the budget. Symmetrically, for each cell within distance \(D\) of \(t\) and each budget, the target stores the last index of a vertex \(y\) in the cell with \(d_H(y,t)\) at most the budget. The query inspects the common cells.
If the first index is at most the last, the two budgets \(a,b\) plus \(2\gamma\) give a candidate \(a+b+2\gamma\) (\Cref{fig:candidate}).
Each endpoint has \(O_\eps(1)\) cells and budgets per scale. There are \(O(\log(n\Phi))\) dyadic scales, which gives this factor in the space.

The query does not know \(D\). If a scale has a candidate, so does every larger scale. So a binary search finds the first scale \(D_0\) with a candidate, and \(D_0\le D\). A candidate at \(D_0\) certifies that \(d_H(s,t)<4D_0\), so \(D\) is one of \(D_0,2D_0,4D_0\). The query evaluates these three scales. The binary search gives the factor \(1+\log\log(n\Phi)\) in the query time (\Cref{thm:length-distance}).

For the hop distance, a clique costs at most one extra hop. Suppose that a shortest path meets a clique \(K\). Then the smallest distance from \(s\) to \(K\), plus one, plus the smallest distance from \(K\) to \(t\), is at most \(d_{\rm hop}(s,t)+1\). For a transitive path, we use the path indices of de Berg~\cite{deberg2023note}. Here no grid is needed, since the arc that joins two vertices of the path costs exactly one hop, however long it is. The budgets are the powers of \(1+\eps\). For each budget, a source stores the first index of a path vertex within the budget, and a target stores the last index of a path vertex that reaches it within the budget. If the first index is at most the last, the two vertices are joined by at most one hop. This gives the guarantee \((1+\eps)d_{\rm hop}(s,t)+1\).

For stretch \(4/3\), we take \(\eps=1/12\) and answer distances one and two exactly.
Distance one is the test \(|st|\le\rho_s\).

For distance two, we lift the disks to planes in \(\RR^3\) and use a hierarchical cutting~\cite{chazelle1993cutting} with parameter \(q=n^{1/3}\), which gives the space \(O(nq^2+n^2/q)=O(n^{5/3})\) (\Cref{lem:two-hops}).

\paragraph{Efficient construction.}
We outline the construction of each oracle.
For the reachability oracle, the tables of one history take \(O(n\sqrt{r_i})\) time, by reachability searches from its \(O(\sqrt{r_i})\) portals in the linear-size reachability-preserving subgraph of An and Oh~\cite{an2022reachability}.
There are \(O(n/r_i)\) histories at stage \(i\), so a stage takes \(O(n^2/\sqrt{r_i})\) time, up to factors polynomial in \(k\).
Since \(r_i\ge n^{1/4}\), this is \(O(n^{15/8})\), which is where \(15/8\) comes from (\Cref{sec:preprocessing}).
For the weighted distance oracle, Dijkstra's algorithm from every vertex computes all spanner distances in \(O_\eps(n^2\log n)\) time.
For every endpoint, region, and scale, one scan of the disjoint paths of the cover takes \(O(n)\) time, which gives \(O_\eps((n^3/r)\log(n\Phi))=O_\eps(n^{7/3}\log(n\Phi))\) for \(r=n^{2/3}\).
For the hop-distance oracles, the construction time is linear in their space up to polylogarithmic factors (\Cref{thm:hop-distance}).
A search that settles a vertex \(v\) finds the unreached vertices of \(D_v\), and, in the reverse graph, the unreached vertices \(w\) with \(v\in D_w\).
Both are queries to a dynamic lower envelope of planes, which the structure of Kaplan, Mulzer, Roditty, Seiferth, and Sharir~\cite{kaplan2020dynamicvoronoi} supports in polylogarithmic amortized time.
So a search in an induced subgraph with \(m\) vertices takes near-linear time (\Cref{lem:hop-search}).
For the transitive paths, one search per prefix would be too slow.
Instead, we use that the distance from a source to the first \(j\) vertices of a path decreases as \(j\) grows.
Since it is at most \(n\), it drops by a factor larger than \(1+\eps\) only \(O(\eps^{-1}\log n)\) times.
So a \((1+\eps)\)-approximation for each source needs only \(O(\eps^{-1}\log n)\) intervals of indices.
We compute such intervals, \(O(\eps^{-1}n\log^3n)\) in total, for all sources together by adapting the offline incremental shortest-path algorithm of G{\'o}rkiewicz and Karczmarz~\cite{gorkiewicz2025incremental} (\Cref{lem:prefix-distances}).
The distance oracles are proved in \Cref{sec:distance}.

\paragraph{Planar representations.}
For \Cref{thm:planar-threshold}, we derive a contradiction with the strong Hanani--Tutte theorem as for \Cref{thm:vc}, now for \(K_{3,3}\), which has a drawing with one crossing.
We build the transmission graph along such a drawing. We replace each edge by a strongly connected chain of points that reaches the two endpoints of the edge. At the crossing, the horizontal chain has points \((\pm L/2,0)\) of radius \(L\). The vertical chain has points \((0,\pm1/2)\) of radius one, at distance \(\sqrt{L^2+1}/2\) from them. For \(L>\sqrt3\), this distance is larger than one and smaller than \(L\). So the horizontal chain reaches the vertical one but not conversely (\Cref{fig:gadget}).

Now suppose that a planar digraph \(D\) represents the reachability of these points. Fix a planar embedding of \(D\), and choose a point on each chain. We draw each edge of \(K_{3,3}\) along paths of \(D\) from this point to the two endpoints of the edge. Two such paths can meet only at a common vertex of \(D\), and then both of their starting points reach both of their endpoints. Of two edges without a common endpoint, at least one of them is not the edge through the horizontal chain, and its chain reaches only the two endpoints of its own edge. So edges without a common endpoint are drawn disjointly. As for \Cref{thm:vc}, the strong Hanani--Tutte theorem gives a contradiction.
The full construction, with the choice of the scaling and of the chains, is in \Cref{sec:planar}.

\paragraph{Few unsafe crossings.}
Beyond \(\sqrt3\), the planarization of Kaplan et al.~\cite{kaplan2020reachability} fails only at unsafe pairs of crossing arcs (\Cref{fig:unsafe}\textbf{(a)}). For \Cref{thm:unsafe}, let \(X\) contain an endpoint of every unsafe pair. Their planarization applies to \(G-X\).
The reachability labels of Thorup~\cite{thorup2004compact} for the planarization have \(O(\log n)\) words per vertex, which gives the \(O(n\log n)\) space. A path through \(X\) exists if and only if the vertices of \(X\) reachable from \(s\) include one that reaches \(t\). By \Cref{thm:vc}, there are \(O(|X|^4)\) such sets on each side, so a table of size \(O(|X|^8)\) answers this.
The proofs of \Cref{thm:unsafe} and \Cref{cor:outliers} are in \Cref{sec:unsafe}.

\section{The VC Dimension of Reachability}\label{sec:traces}
In this section we prove \Cref{thm:vc}, which bounds the VC dimension of reachability in transmission graphs by four.
First, we prove a crossing property of directed paths in transmission graphs.

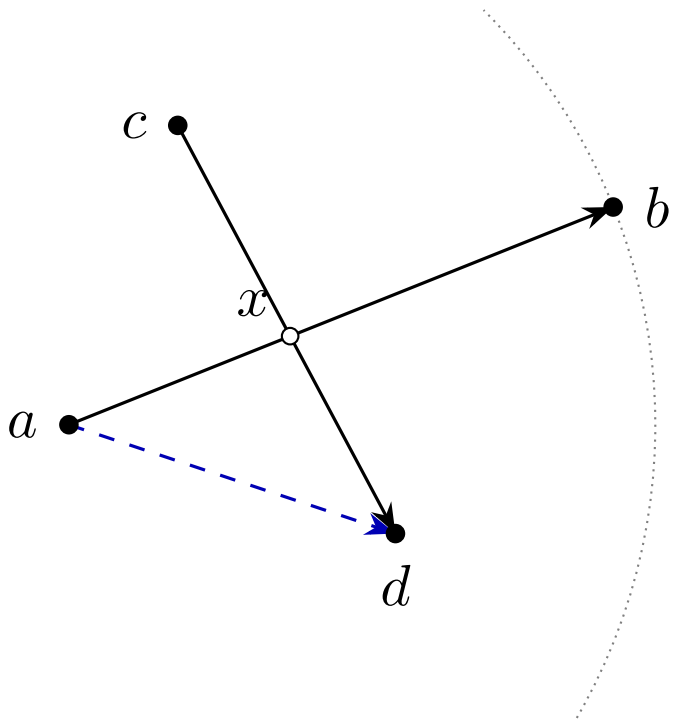
\begin{figure}[t]
    \centering
    \begin{tikzpicture}[x=0.9cm,y=0.9cm,
        pt/.style={circle,fill=black,inner sep=1.3pt},
        arc/.style={-{Stealth[length=2mm]},semithick},
        new/.style={-{Stealth[length=2mm]},semithick,dashed,blue!70!black}]
        \coordinate (A) at (0,0);
        \coordinate (B) at (4,1.6);
        \coordinate (C) at (0.8,2.2);
        \coordinate (D) at (2.4,-0.8);
        \draw[densely dotted,gray] ([shift={(-30:4.31)}]A) arc[start angle=-30,end angle=45,radius=4.31];
        \draw[arc] (A) -- (B);
        \draw[arc] (C) -- (D);
        \draw[new] (A) -- (D);
        \foreach \p/\n/\pos in {A/a/left,B/b/right,C/c/left,D/d/below} {
            \node[pt,label=\pos:{\(\n\)}] at (\p) {};
        }
        \node[circle,fill=white,draw=black,inner sep=1.1pt] (X) at (1.626,0.651) {};
        \node[above left=0pt] at (X) {\(x\)};
    \end{tikzpicture}
    \caption{Crossing arcs \(a\to b\) and \(c\to d\) with \(|xd|\le|xb|\).
    The disk of \(a\) (dotted) contains \(d\), so \(a\to d\) is an arc (dashed).}
    \label{fig:crossing}
\end{figure}

\begin{lemma}[Crossing paths]\label{lem:crossing}
Let \(\pi\) be a path from \(s\) to \(t\) and \(\pi'\) a path from \(s'\) to \(t'\) in a transmission graph. If the drawings of \(\pi\) and \(\pi'\) intersect, then \(s\reach t'\) or \(s'\reach t\).
\end{lemma}

\begin{proof}
Suppose the segments of an arc \(a\to b\) of \(\pi\) and an arc \(c\to d\) of \(\pi'\) meet at \(x\) (\Cref{fig:crossing}). If \(|xd|\le |xb|\), then
\[
    |ad|\le |ax|+|xd|\le |ax|+|xb|=|ab|\le\rho_a,
\]
so \(a\to d\) is an arc, and \(s\reach a\to d\reach t'\). If \(|xb|<|xd|\), the same argument gives the arc \(c\to b\), and \(s'\reach c\to b\reach t\).
\end{proof}

Next, we prove \Cref{thm:vc}.
\vcdimension*

\begin{proof}
Let \(H\) be a transmission graph. Suppose that the sets \(R^{\mathrm{out}}_H(p)\) of vertices reachable from \(p\) shatter five vertices \(t_1,\ldots,t_5\), which we call terminals. Following Chang, Gao, and Le~\cite{chang2024diameter}, we use these terminals as the vertices of \(K_5\). For each \(1\le i<j\le 5\), shattering gives a vertex \(s_{ij}\) that reaches exactly \(t_i\) and \(t_j\) among the five terminals. Choose a directed path from \(s_{ij}\) to each of them. Ignoring the directions of the arcs, the union of the two paths is a connected polygonal set that contains \(t_i\) and \(t_j\). Draw the edge \(t_it_j\) along a simple curve from \(t_i\) to \(t_j\) contained in this union (\Cref{fig:k5}).

Consider two edges \(t_it_j\) and \(t_at_b\) with no common endpoint. If their curves meet, a path from \(s_{ij}\) meets a path from \(s_{ab}\). By \Cref{lem:crossing}, \(s_{ij}\) reaches one of \(t_a,t_b\), or \(s_{ab}\) reaches one of \(t_i,t_j\). Both possibilities contradict the choice of these vertices. Thus the two curves are disjoint.

\begin{figure}[t]
    \centering
    \begin{tikzpicture}[x=1.05cm,y=1.05cm,
        pt/.style={circle,fill=black,inner sep=1.2pt},
        term/.style={circle,draw=black,fill=white,inner sep=1.5pt},
        walk/.style={-{Stealth[length=2mm]},semithick,decorate,decoration={snake,amplitude=0.5mm,segment length=3mm,post length=1.5mm}}]
        \foreach \i in {1,...,5} \coordinate (T\i) at ({90-72*(\i-1)}:2.1);
        \coordinate (S13) at (0.85,0.5);
        \coordinate (S24) at (0.1,-0.85);
        \draw[walk,blue!70!black] (S13) -- (T1);
        \draw[walk,blue!70!black] (S13) -- (T3);
        \draw[walk,red!70!black] (S24) -- (T2);
        \draw[walk,red!70!black] (S24) -- (T4);
        \node[pt,label=right:{\(s_{13}\)}] at (S13) {};
        \node[pt,label=below:{\(s_{24}\)}] at (S24) {};
        \node[circle,draw=black,fill=white,inner sep=1.7pt,thick] at (0.966,-0.166) {};
        \foreach \i/\pos in {1/above,2/right,3/below right,4/below left,5/left} \node[term,label=\pos:{\(t_{\i}\)}] at (T\i) {};
    \end{tikzpicture}
    \caption{The edges \(t_1t_3\) and \(t_2t_4\) of \(K_5\), drawn along paths from \(s_{13}\) and \(s_{24}\).
    If the paths meet (circle), the crossing paths lemma applies.}
    \label{fig:k5}
\end{figure}
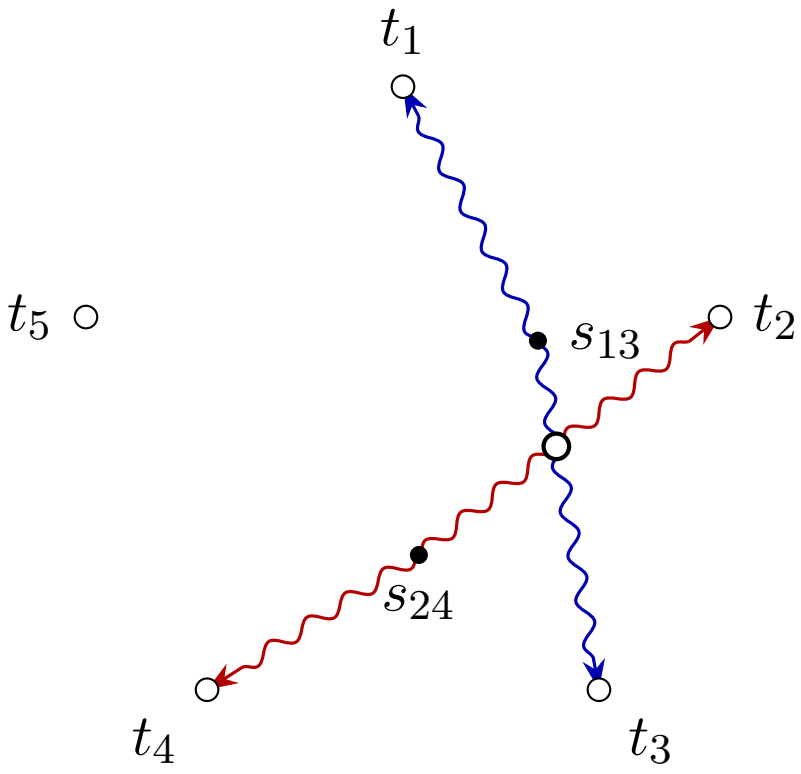

If instead the sets \(R^{\mathrm{in}}_H(p)\) of vertices that reach \(p\) shatter the five terminals, choose \(s_{ij}\) so that exactly \(t_i\) and \(t_j\) among the terminals reach it. Draw \(t_it_j\) using the two paths from these terminals to \(s_{ij}\). If the curves of two edges with no common endpoint meet, \Cref{lem:crossing} now implies that a terminal of one pair reaches the vertex chosen for the other pair. Again this contradicts the choice of that vertex.

In either case, the curve of \(t_it_j\) avoids every other terminal \(t_a\), since \(t_a\) is an endpoint of an edge \(t_at_b\) with \(b\notin\{i,j,a\}\), and the curve of \(t_at_b\) is disjoint from the curve of \(t_it_j\).
By the strong Hanani--Tutte theorem (\Cref{lem:hanani-tutte}), a graph with such a drawing is planar. This contradicts the nonplanarity of \(K_5\).
\end{proof}

By the Sauer--Shelah lemma (\Cref{lem:sauer-shelah}), for every transmission graph \(H\) and every \(Z\subseteq V(H)\), there are at most \(\sum_{j=0}^4\binom{|Z|}{j}=O(|Z|^4)\) distinct sets \(R^{\mathrm{out}}_H(p)\cap Z\), and the same holds for \(R^{\mathrm{in}}_H(p)\cap Z\).

The bound of four is tight for the sets of vertices reachable from a vertex. The construction in \Cref{sec:vc-tight} attaches points to the edges and faces of a plane drawing of \(K_4\), so that each of them reaches exactly the vertices on its boundary.

We leave open whether the number of traces on \(Z\) is \(O(|Z|^3)\), as for the subsets of a point set cut out by disks.
This would reduce the number of representative sources of a region with \(O(r)\) points, one for each trace on its portals plus its \(O(r)\) interior sources (\Cref{sec:source-reduction}), from \(O(r^2)\) to \(O(r^{3/2})\), and a single division would give \(O(n^{8/5})\) space.

\bibliography{bibliography}

\section*{AI Statement}
AI tools (latest Claude and ChatGPT for regular users) were used to edit the text and to check proof correctness. The main ideas were suggested by the authors, and the AI tools were also used for discussions on the matter and polishing the results.

\appendix
\section{Tightness of the VC Dimension Bound}\label{sec:vc-tight}

In this section we show that the bound of \Cref{thm:vc} is tight for the sets of vertices reachable from a vertex. In a plane drawing of \(K_4\), every pair of the four vertices is joined by an edge and every triple bounds a face. We add points for the edges and the faces that reach exactly the vertices on their boundary.

\begin{proposition}[Tightness]\label{prop:vc-tight}
There is a transmission graph in which the sets of vertices reachable from a vertex shatter four vertices.
\end{proposition}

\begin{proof}
First, we fix a drawing. Take a plane drawing of \(K_4\). Let \(I\) be the directed graph whose nodes are the four vertices, the six edges, and the four faces of this drawing, with an arc from each face to its three boundary edges and from each edge to its two endpoints. The graph \(I\) is planar and has maximum degree four, so it has a planar drawing with axis-parallel polygonal edges~\cite{tamassia1987embedding}. In such a drawing, the edges at a node leave it in distinct axis directions. After scaling, we may assume that every edge of \(I\) is straight within distance \(10\) of its endpoints, and that two points on different edges of \(I\) are at distance more than \(5\) unless both are within distance \(10\) of a common endpoint.

Second, we place the points. Put a point of radius one at every node. For an arc of \(I\) from \(X\) to \(Y\), put a \emph{wire} of points along its drawing, such that consecutive points are at distance at most one, the first point is at distance one from \(X\), the last point is at distance two from \(Y\) and has radius two, and the second-to-last point is at distance three from \(Y\). All other points of the wire have radius one. Then \(X\) reaches the wire and the wire reaches \(Y\). The node \(Y\) does not reach the wire, since every point of the wire is at distance at least two from \(Y\).

Third, we show that there are no other arcs between different wires and nodes, except from the first point of a wire back to its tail, which leaves the reachable sets below unchanged since the tail already reaches the wire. Consider two wires at a common node \(Z\), and place \(Z\) at the origin. Near \(Z\), they lie on two axis rays, and every point on them is at distance at least one from \(Z\). Two points of radius one on different rays are at distance at least \(\sqrt2\). A last point at distance two from \(Z\) has radius two, and it is at distance at least \(\sqrt5\) from every point of the other wire, since that wire has no point at distance less than one from \(Z\), and no point at distance less than two if it also ends at \(Z\). All other pairs of points on different wires are at distance more than \(5\), and every radius is at most two.

Hence a vertex of \(K_4\) reaches no other vertex, an edge reaches exactly its two endpoints, and a face reaches exactly the three vertices on its boundary. Finally, add two points at distance more than two from all other points and from each other. The first has radius one, so it reaches no vertex. The second has a disk that contains all other points, so it reaches all four vertices. Every other radius is at most two, so no other point reaches these two points, and the traces above do not change. Hence every subset of the four vertices is a trace.
\end{proof}

\section{The Reachability Oracle}\label{sec:oracle}

In this section we prove \Cref{thm:oracle,cor:loglog}. We first reduce the sources for one region (\Cref{sec:source-reduction}), then compose these reductions along the regions that contain the target (\Cref{sec:hierarchy}), and finally bound the space (\Cref{sec:space}).

\reachabilityoracle*

\begin{corollary}[Near-\(n^{3/2}\) space]\label{cor:loglog}
There is a reachability oracle for transmission graphs that uses \(O(n^{3/2}(\log\log n)^3)\) space and answers queries in \(O(\log\log n)\) worst-case time. The oracle can be constructed in \(O(n^{15/8}(\log\log n)^3)\) expected time.
\end{corollary}

Both results follow from an oracle with \(k\) stages. At each stage, the query applies the source reduction of \Cref{sec:source-reduction} to the region of the target at one scale.

\begin{lemma}[Oracle with \(k\) stages]\label{lem:k-stage}
Let \(\eta_k=1/(2(2^k-1))\).
For every integer \(k\ge2\), there is a reachability oracle for transmission graphs that uses \(O(k^3n^{3/2+\eta_k})\) space and answers queries in \(O(k)\) worst-case time. It can be constructed in \(O(k^3n^{15/8})\) expected time.

\end{lemma}

\begin{proof}[Proof of \Cref{thm:oracle,cor:loglog}]
For \Cref{thm:oracle}, take \(k=\max\{2,\lceil\log_2(1+1/(2\eps))\rceil\}\). Then \(2^k-1\ge1/(2\eps)\), so \(\eta_k\le\eps\), and \(k=O(1+\log(1+1/\eps))\) is a constant. For \Cref{cor:loglog}, take \(k=\lceil\log_2(1+\log_2 n)\rceil\). Then \(2^k-1\ge\log_2 n\), so \(n^{\eta_k}\le n^{1/(2\log_2 n)}=\sqrt2\), and \(k=O(\log\log n)\). In both cases \Cref{lem:k-stage} gives the claimed bounds.
\end{proof}

We prove \Cref{lem:k-stage} in the rest of this section and in \Cref{sec:preprocessing}.

The oracle uses divisions of the plane into regions with small covers, as in \Cref{sec:overview}. Fix a \emph{root square} that contains \(P\). Recursively splitting each square into four equal children gives the \emph{dyadic squares}, which form a quadtree. A \emph{region} is a dyadic square \(Q\) or the difference \(Q\setminus J\) of \(Q\) and a proper dyadic descendant \(J\). We call \(Q\) the \emph{outer square} and \(J\) the \emph{hole} of the region, and both are its \emph{defining squares}. A \emph{division} is a partition of the root square into regions.
The \emph{cover} of a region is a partition of the vertices whose disks meet the sides of its defining squares into transitive paths and bidirected cliques.
The following lemma provides the divisions used by the oracle.
Its proof is geometric and does not depend on the rest of the oracle, so we defer it to \Cref{sec:division}.
The idea is in the paragraphs ``Covering the disks on a boundary'' and ``Choosing the regions'' of \Cref{sec:overview}.

\begin{lemma}[Divisions with small covers]\label{lem:division}
Given an integer \(k\ge2\) and integers \(r_1,\ldots,r_{k-1}\) in \([2,n]\), we can construct a division at every scale \(r_i\) using a common shifted dyadic grid. The division at scale \(r_i\) has \(O(kn/r_i)\) regions, each containing \(O(r_i)\) points of \(P\). Each region has a cover of \(O(1)\) transitive paths and \(O(\sqrt{r_i})\) bidirected cliques.

The divisions take \(O(n\log n+k\sum_{i<k} n^2/r_i)\) expected time to construct. Once a region is given, its cover can be constructed in \(O(n\log n)\) time.
\end{lemma}

\subsection{Reducing the Sources for One Region}\label{sec:source-reduction}
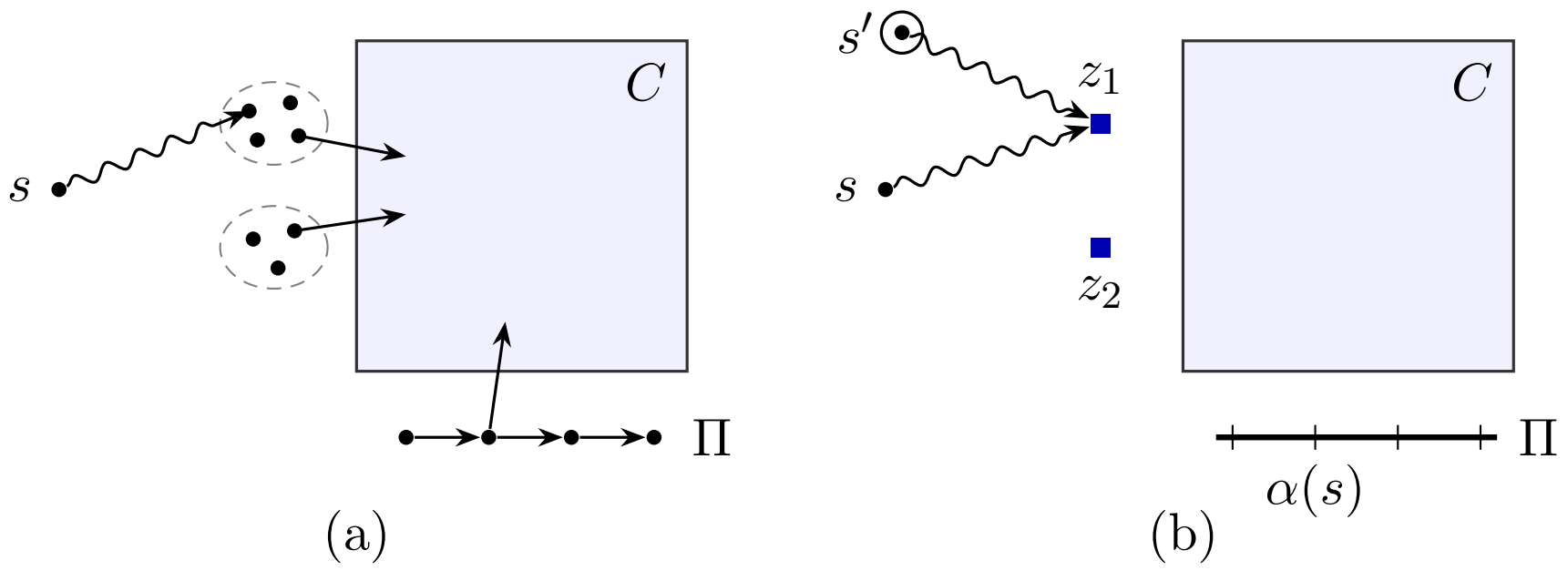
\begin{figure}[t]
    \centering
    \begin{tikzpicture}[x=0.6cm,y=0.6cm,
        pt/.style={circle,fill=black,inner sep=1.1pt},
        portal/.style={rectangle,fill=blue!70!black,inner sep=2pt},
        arc/.style={-{Stealth[length=1.8mm]},semithick},
        walk/.style={-{Stealth[length=1.8mm]},semithick,decorate,decoration={snake,amplitude=0.5mm,segment length=2.5mm,post length=1.5mm}}]
        \fill[blue!6] (4,0) rectangle (8,4);
        \draw[black!80,semithick] (4,0) rectangle (8,4);
        \node at (7.5,3.5) {\(C\)};
        \draw[gray,densely dashed] (3,3) ellipse[x radius=0.65,y radius=0.5];
        \draw[gray,densely dashed] (3,1.5) ellipse[x radius=0.65,y radius=0.5];
        \foreach \p in {(2.7,3.15),(3.2,3.25),(3.3,2.85),(2.8,2.8),(2.75,1.6),(3.25,1.7),(3.05,1.25)} \node[pt] at \p {};
        \foreach \i/\x in {1/4.6,2/5.6,3/6.6,4/7.6} \node[pt] (a\i) at (\x,-0.8) {};
        \foreach \i/\j in {1/2,2/3,3/4} \draw[arc] (a\i) -- (a\j);
        \node at (8.3,-0.8) {\(\Pi\)};
        \draw[arc] (3.3,2.85) -- (4.6,2.6);
        \draw[arc] (3.25,1.7) -- (4.6,1.9);
        \draw[arc] (a2) -- (5.8,0.6);
        \node[pt,label=left:{\(s\)}] (s1) at (0.4,2.2) {};
        \draw[walk] (s1) -- (2.7,3.15);
        \node at (4,-2) {(a)};
        \begin{scope}[shift={(10,0)}]
            \fill[blue!6] (4,0) rectangle (8,4);
            \draw[black!80,semithick] (4,0) rectangle (8,4);
            \node at (7.5,3.5) {\(C\)};
            \node[portal,label=above:{\(z_1\)}] (z1) at (3,3) {};
            \node[portal,label=below:{\(z_2\)}] (z2) at (3,1.5) {};
            \draw[very thick] (4.4,-0.8) -- (7.8,-0.8);
            \foreach \x in {4.6,5.6,6.6,7.6} \draw (\x,-0.95) -- (\x,-0.65);
            \node at (8.3,-0.8) {\(\Pi\)};
            \node[below] at (5.6,-0.9) {\(\alpha(s)\)};
            \node[pt,label=left:{\(s\)}] (s2) at (0.4,2.2) {};
            \draw[walk] (s2) -- (z1);
            \node[pt,label=left:{\(s'\)}] (s3) at (0.6,4.1) {};
            \draw[semithick] (s3) circle[radius=0.25];
            \draw[walk] (s3) -- (z1);
            \node at (4,-2) {(b)};
        \end{scope}
    \end{tikzpicture}
    \caption{(a) The tails of the entering arcs of \(C\) form cliques (dashed) and transitive paths, such as \(\Pi\). (b) Each clique is replaced by its portal, and \(\Pi\) by the index \(\alpha(s)\) of a source \(s\). The sources \(s\) and \(s'\) reach the same portals, so both are represented by \(s'\) (circled).}
    \label{fig:reduction}
\end{figure}

Fix a region \(C\) of the division at scale \(r\) from \Cref{lem:division} and an induced subgraph \(H\) of \(G\).
Then \(|C\cap P|=O(r)\), and the cover of \(C\) has \(O(1)\) transitive paths and \(O(\sqrt r)\) bidirected cliques.

We state the reduction for an induced subgraph, since the hierarchy of \Cref{sec:hierarchy} applies it to the graph that remains after the earlier stages. Restrict the cover of \(C\) to \(V(H)\).
Let \(H'\) be the induced subgraph obtained from \(H\) by deleting the vertices of the restricted transitive paths.

For a restricted transitive path \(\Pi=(p_1,\ldots,p_h)\), let \(\alpha_\Pi(u)\) be the first index of a vertex of \(\Pi\) reachable from \(u\) in \(H\), and let \(\beta_\Pi(t)\) be the last index of a vertex of \(\Pi\) that reaches \(t\) in \(H\).

From each restricted clique, choose one vertex as a \emph{portal}, and let \(Z_C\) be the set of portals. A vertex is \emph{exterior} if it lies outside \(C\), and \emph{interior} otherwise.

\begin{lemma}[Source reduction]\label{lem:source-reduction}
Let \(u,t\in V(H)\) with \(t\in C\).
\begin{enumerate}
    \item \(u\reach_H t\) if and only if \(\alpha_\Pi(u)\le\beta_\Pi(t)\) for a restricted transitive path \(\Pi\), or
     \(u,t\in V(H')\) and \(u\reach_{H'}t\).
    \item If \(u,t\in V(H')\) and \(u\) is exterior, then \(u\reach_{H'}t\) if and only if \(z\reach_{H'}t\) for some \(z\in R^{\mathrm{out}}_{H'}(u)\cap Z_C\).
    \item There is a map \(\sigma\) from \(V(H')\) to a set \(S_C\subseteq V(H')\) of \(O(r^2)\) vertices such that \(u\reach_{H'}t\iff\sigma(u)\reach_{H'}t\) for all \(u\in V(H')\) and \(t\in V(H')\cap C\).
\end{enumerate}
\end{lemma}

\begin{proof}
First, we prove (1) (\Cref{fig:portal}\textbf{(b)}). If \(\alpha_\Pi(u)\le\beta_\Pi(t)\), then \(u\reach_H p_{\alpha_\Pi(u)}\), the vertex \(p_{\alpha_\Pi(u)}\) equals \(p_{\beta_\Pi(t)}\) or has an arc to it, and \(p_{\beta_\Pi(t)}\reach_H t\). Conversely, a path from \(u\) to \(t\) in \(H\) either contains a vertex \(p_j\) of some \(\Pi\), and then \(\alpha_\Pi(u)\le j\le\beta_\Pi(t)\), or it is a path in \(H'\).

Second, we prove (2). A path from \(u\) to \(t\) in \(H'\) has an arc \(x\to y\) with \(x\notin C\) and \(y\in C\) (\Cref{fig:portal}\textbf{(a)}). The segment \(xy\) lies in \(D_x\) and crosses the boundary of \(C\), so \(D_x\) meets a side of a defining square of \(C\). Since \(x\) is not deleted, it belongs to a restricted clique. Let \(z\) be its portal. Then \(u\reach_{H'}x\to z\) and \(z\to x\to y\reach_{H'}t\). The converse follows by concatenating the paths through \(z\).

Third, we prove (3). Let \(\sigma(u)=u\) for interior vertices \(u\). For exterior vertices, choose one exterior vertex of \(H'\) for each distinct trace \(R^{\mathrm{out}}_{H'}(u)\cap Z_C\), and let \(\sigma(u)\) be the vertex chosen for the trace of \(u\). By (2), \(\sigma\) preserves reachability to every \(t\in V(H')\cap C\). There are \(O(r)\) interior vertices. By \Cref{thm:vc} applied to \(H'\), there are \(O(|Z_C|^4)=O(r^2)\) distinct traces (\Cref{fig:reduction}\textbf{(b)}).
\end{proof}

\subsection{The Hierarchy and Queries}\label{sec:hierarchy}

A query carries a source ID from stage to stage. At stage \(i\), the target determines the region and the table to use, and the query either answers by a comparison or replaces the source by its representative. The representatives depend on all earlier regions of the target, so the tables are indexed by histories, which we define next.

Use integer scales \(r_1\ge\cdots\ge r_{k-1}\) in \([2,n]\), specified in \Cref{sec:space}, and set \(r_k=1\). Construct their divisions by \Cref{lem:division}. For a target \(t\) and a stage \(i<k\), let \(C_i(t)\) be the region of the division at scale \(r_i\) that contains \(t\). The \emph{history} of \(t\) through stage \(i\) is the tuple \((C_1(t),\ldots,C_i(t))\) (\Cref{fig:scales}). Deleting the last region of a history gives its \emph{parent}.
At stage \(k\), the \emph{terminal history} of a target is the target itself, and its parent is its history through stage \(k-1\).

Each history has a graph and a set of representative sources with consecutive \emph{source IDs}. The empty history has graph \(G\) and one source ID per vertex. For a history at stage \(i<k\), let \(H\) be the graph of its parent, and apply \Cref{lem:source-reduction} to \(H\) and its last region \(C=C_i(t)\). The graph of the history is \(H'\), and its representative sources are the set \(S_C\). The graph and the representatives depend only on the history.

\paragraph{Stored tables.}
For each target, we store its history ID at every stage. For a history at stage \(i<k\), the \emph{transition table} has one entry per source ID \(u\) of its parent. The entry stores \(\alpha_\Pi(u)\) for each restricted transitive path \(\Pi\), a flag that tells whether \(u\) was deleted, and otherwise the source ID of \(\sigma(u)\). For each target with this history that is present in the parent graph, we store \(\beta_\Pi(t)\) for each path \(\Pi\) and a deletion flag. A terminal history stores, for every source ID of its parent, whether that source reaches the target in the parent graph.

\paragraph{Query.}
Start with the source ID of \(s\). At each stage \(i<k\), use the history ID of \(t\) and the current source ID \(u\) to retrieve \(\alpha_\Pi(u)\) and \(\beta_\Pi(t)\). Return yes if \(\alpha_\Pi(u)\le\beta_\Pi(t)\) for some \(\Pi\). Otherwise, return no if \(u\) or \(t\) was deleted. If neither was deleted, replace \(u\) by \(\sigma(u)\). At stage \(k\), return the stored answer for the current source ID.

We show by induction on \(i\) that whenever the query reaches stage \(i\) with current source \(u\), we have \(u\reach_H t\iff s\reach_G t\), where \(H\) is the parent graph. At stage \(i\), parts (1) and (3) of \Cref{lem:source-reduction} either answer the question or show that \(u\) and \(\sigma(u)\) have the same answer in the graph of the current history, which is the parent graph of stage \(i+1\). Hence the terminal answer is correct. Each stage uses \(O(1)\) lookups and comparisons, so the query time is \(O(k)\).

\subsection{Space}\label{sec:space}
The transition tables are stored once per history, so we first bound the number of histories.

\begin{lemma}[Number of histories]\label{lem:histories}
The number of histories through stage \(i<k\) is \(O(k^2n/r_i)\).
\end{lemma}

\begin{proof}
Consider the family of the root square and all defining squares of regions in the divisions at scales \(r_1,\ldots,r_i\). These squares are laminar, since they belong to a common dyadic grid. Thus the smallest square of the family that contains a target determines all squares of the family that contain it. These squares determine the region of the target at every stage, also for regions with a hole. Hence the number of histories is at most the size of the family, which is \(O(\sum_{j\le i}kn/r_j)=O(k^2n/r_i)\) by \Cref{lem:division} and \(r_j\ge r_i\).
\end{proof}

At stage \(1\), each history has a transition table with \(n\) entries, so these tables use \(O(k^2n^2/r_1)\) space. At a stage \(2\le i<k\), the parent of a history has \(O(r_{i-1}^2)\) source IDs by \Cref{lem:source-reduction}, so these tables use \(O(k^2nr_{i-1}^2/r_i)\) space. The at most \(n\) terminal histories use \(O(nr_{k-1}^2)\) space, and the target entries use \(O(kn)\) space.

We choose the scales to balance these bounds. Write \(r_i=\lceil n^{a_i}\rceil\). For a space exponent \(3/2+\eta_k\), the first stage requires \(2-a_1=3/2+\eta_k\), and each later stage requires \(1+2a_{i-1}-a_i=3/2+\eta_k\). Together with \(a_k=0\), this gives
\begin{equation}\label{eq:scales}
    a_i=\tfrac12-(2^i-1)\eta_k \qquad (1\le i\le k).
\end{equation}
Every nonterminal scale has \(a_i\ge a_{k-1}=2^{k-2}/(2^k-1)>1/4\), so \(r_i\ge n^{1/4}\). Each of the \(k\) stages uses \(O(k^2n^{3/2+\eta_k})\) space. This gives \(O(k^3n^{3/2+\eta_k})\) space in total. The construction time is analyzed in \Cref{sec:preprocessing}, which completes the proof of \Cref{lem:k-stage}.

\section{Constructing the Divisions}\label{sec:division}

In this section we prove \Cref{lem:division}.

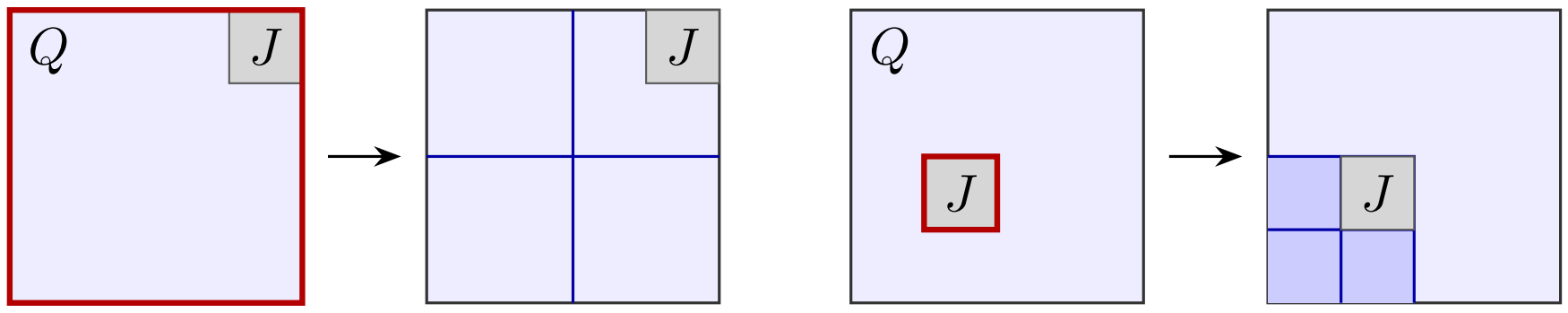
\begin{figure}[t]
    \centering
    \begin{tikzpicture}[x=0.54cm,y=0.54cm,
        border/.style={black!80,semithick},
        hole/.style={fill=black!16,draw=black!65},
        cut/.style={draw=blue!65!black,semithick},
        bad/.style={draw=red!70!black,very thick},
        move/.style={-{Stealth[length=2mm]},semithick}]
        \draw[border,fill=blue!7] (0,0) rectangle (4,4);
        \draw[hole] (3,3) rectangle (4,4);
        \draw[bad] (0,0) rectangle (4,4);
        \node at (3.5,3.5) {\(J\)};
        \node[anchor=north west] at (0,4) {\(Q\)};
        \draw[move] (4.35,2) -- (5.35,2);
        \begin{scope}[shift={(5.7,0)}]
            \draw[border,fill=blue!7] (0,0) rectangle (4,4);
            \draw[cut] (0,2) -- (4,2) (2,0) -- (2,4);
            \draw[hole] (3,3) rectangle (4,4);
            \node at (3.5,3.5) {\(J\)};
        \end{scope}
        \node[anchor=north] at (4.85,-0.3) {(a) Repairing a bad outer square};
        \begin{scope}[shift={(11.5,0)}]
            \draw[border,fill=blue!7] (0,0) rectangle (4,4);
            \draw[hole] (1,1) rectangle (2,2);
            \draw[bad] (1,1) rectangle (2,2);
            \node at (1.5,1.5) {\(J\)};
            \node[anchor=north west] at (0,4) {\(Q\)};
            \draw[move] (4.35,2) -- (5.35,2);
            \begin{scope}[shift={(5.7,0)}]
                \draw[border,fill=blue!7] (0,0) rectangle (4,4);
                \fill[blue!20] (0,0) rectangle (2,2);
                \draw[cut] (0,2) -- (2,2) -- (2,0) (0,1) -- (2,1) (1,0) -- (1,2);
                \draw[hole] (1,1) rectangle (2,2);
                \node at (1.5,1.5) {\(J\)};
            \end{scope}
            \node[anchor=north] at (4.85,-0.3) {(b) Repairing a bad hole};
        \end{scope}
    \end{tikzpicture}
    \caption{Repairing a region with a bad defining square (red). Holes are gray. }
    \label{fig:repair}
\end{figure}

\subsection{The Shifted Grid}

Normalize the points into \([0,1]^2\) by translation and uniform scaling, scaling the radii by the same factor. Use a root square of side eight whose lower-left corner is uniform in \([-4,0]^2\). Recursively splitting each square into four equal children gives a dyadic grid shared by all scales. Fix a scale \(r\) and let \(\lambda=\lceil\sqrt r\rceil\). We call a square of side length \(\ell\) \emph{bad} if its boundary meets more than \(\lambda\) disks of radius less than \(\ell/\lambda\).

\begin{lemma}[Bad squares]\label{lem:bad}
At scale \(r\), the expected number of bad squares in the dyadic grid is \(O(n/r)\).
\end{lemma}

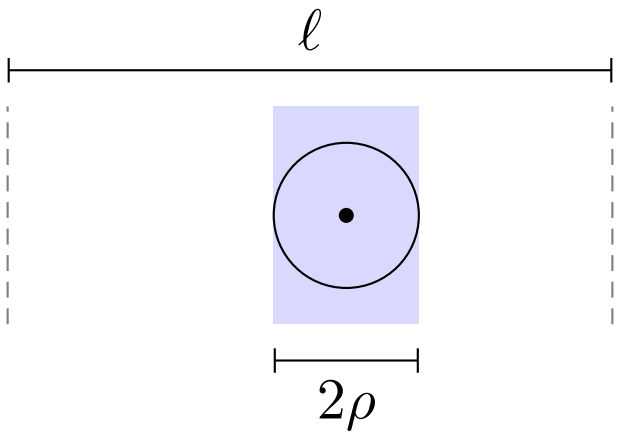
\begin{figure}[t]
    \centering
    \begin{tikzpicture}[x=0.8cm,y=0.8cm]
        \fill[blue!15] (2.2,-0.9) rectangle (3.4,0.9);
        \draw[gray,densely dashed] (0,-0.9) -- (0,0.9) (5,-0.9) -- (5,0.9);
        \draw (2.8,0) circle[radius=0.6];
        \node[circle,fill=black,inner sep=1pt] at (2.8,0) {};
        \draw[|-|] (2.2,-1.2) -- node[below] {\(2\rho\)} (3.4,-1.2);
        \draw[|-|] (0,1.2) -- node[above] {\(\ell\)} (5,1.2);
    \end{tikzpicture}
    \caption{One period of the horizontal shift. A vertical grid line meets the disk if and only if it lies in the shaded strip.}
    \label{fig:shift}
\end{figure}

\begin{proof}
Fix a disk of radius \(\rho\) and a dyadic side length \(\ell\le4\) with \(\rho<\ell/\lambda\). The corner of the root ranges over an interval of length four in each coordinate, so the shift is uniform modulo \(\ell\). A vertical grid line meets the disk if and only if its position modulo \(\ell\) lies in an interval of length \(2\rho\) (\Cref{fig:shift}), which happens with probability \(2\rho/\ell\). The same holds for the horizontal grid lines. Hence the disk meets a horizontal or vertical grid line of spacing \(\ell\) with probability at most \(4\rho/\ell\). In that case, it meets the boundaries of at most a constant number of squares of side \(\ell\), since its diameter is less than \(2\ell/\lambda\le\ell\).

Summing \(\rho/\ell\) over the dyadic lengths \(\ell>\lambda\rho\), the expected number of square boundaries that the disk meets at these side lengths is \(O(1/\lambda)\). Summing over all disks gives \(O(n/\lambda)\) expected disk--square incidences of this kind. Each bad square accounts for more than \(\lambda\) incidences, which gives \(O(n/\lambda^2)=O(n/r)\) expected bad squares.
\end{proof}

\subsection{Partitioning the Points and Repairing the Boundaries}

\paragraph{The initial division.}
Process the point quadtree bottom-up. When a square contains at least \(r\) points that have yet to be assigned, mark it and assign those points to it. Each child contributes fewer than \(r\) unassigned points, so a marked square is assigned at most \(4(r-1)\) points. There are at most \(n/r\) marks. Include the root and assign any unassigned points to it. For each marked square, the points assigned to it are exactly the points in the square with its maximal marked descendants removed.

To express these remainders using only one hole per region, form the compressed tree of the marks, their branching ancestors, and the root. For each square in this tree, process its four quadrants. A quadrant \(A\) with no child of the compressed tree in it is a region. If \(B\) is the unique child in the compressed tree whose square lies in \(A\), use \(A\setminus B\) and continue from \(B\). This gives at most four regions per tree node. Each region lies in a single remainder, since every marked square is a node in the compressed tree. There are \(O(n/r)\) nodes and hence \(O(n/r)\) regions of at most \(4r\) points each. Since every quadrant of a node contains at most one of its children in the compressed tree, these regions partition the root square.

\paragraph{Boundary repair.}
Refine a region whenever one of its defining squares is bad (\Cref{fig:repair}).
\begin{enumerate}
    \item If its outer square \(Q\) is bad, split the region at the four children of \(Q\). If there is a hole, keep it in the child containing it.
    \item If its hole \(J\) is bad, separate the three siblings of \(J\) as square regions. The remaining region has the same outer square and a hole equal to the parent of \(J\).
\end{enumerate}

A bad square \(Q\) can be repaired as an outer square at most once. A region with outer square \(Q\) contains at least three quadrants of \(Q\), so two such regions intersect. Since refinements only split regions, every later region with outer square \(Q\) would be contained in the region that was repaired at \(Q\). After that repair, every region contained in it lies in a single quadrant of \(Q\), so no later region has outer square \(Q\). The same bound applies when a hole repair creates the square region \(Q\). A bad square \(J\) can also be repaired as a hole at most once. Every region with hole \(J\) contains all three siblings of \(J\), and the first repair places them in separate regions. Subsequent refinements cannot put them back together. Consequently, the number of repairs is at most twice the number of bad squares.

\paragraph{Repair budget.}
We restart with a new shift whenever a scale \(r_i\) needs more than \(ckn/r_i\) repairs, for a sufficiently large absolute constant \(c\). The budget is needed since \Cref{lem:bad} bounds the number of bad squares only in expectation, while \Cref{lem:division} requires \(O(kn/r_i)\) regions for every accepted shift. By \Cref{lem:bad} and Markov's inequality, a scale exceeds its budget with probability at most \(1/(2(k-1))\), so a shift is accepted with probability at least \(1/2\). Every accepted shift produces \(O(kn/r_i)\) regions at each scale \(r_i\). We analyze the construction time in \Cref{sec:preprocessing}.

\begin{figure}[t]
    \centering
    \begin{tikzpicture}[x=0.75cm,y=0.75cm,
        side/.style={very thick},
        ctr/.style={circle,fill=black,inner sep=0.9pt},
        arc/.style={-{Stealth[length=1.6mm]},semithick,blue!70!black}]
        \draw[side] (0,0) -- (4,0);
        \foreach \x/\y/\r in {0.6/0.12/0.18,1.5/-0.1/0.15,2.6/0.1/0.2,3.3/-0.15/0.18} {
            \draw (\x,\y) circle[radius=\r];
            \node[ctr] at (\x,\y) {};
        }
        \node[anchor=north] at (2,-1.9) {(a) radius below \(\ell/\lambda\)};
        \begin{scope}[shift={(5.2,0)}]
            \draw[gray!50,step=0.3] (0,-1.2) grid (3.9,1.2);
            \fill[blue!25] (1.5,0.3) rectangle (1.8,0.6);
            \draw[side] (0,0) -- (4,0);
            \draw (1.58,0.42) circle[radius=0.75];
            \draw (1.72,0.5) circle[radius=0.66];
            \node[ctr] at (1.58,0.42) {};
            \node[ctr] at (1.72,0.5) {};
            \node[anchor=north] at (2,-1.9) {(b) radius in \([a,2a)\)};
        \end{scope}
        \begin{scope}[shift={(10.6,0)}]
            \begin{scope}
                \clip (-0.4,-1.7) rectangle (4.4,3.4);
                \draw (2.1,2.9) circle[radius=3.3];
                \draw (0.9,2.6) circle[radius=3.0];
            \end{scope}
            \draw[side] (0.8,0) -- (2.8,0);
            \coordinate (o) at (1.6,-0.2);
            \fill[blue!12] (o) -- ++(60:3.3) arc[start angle=60,end angle=120,radius=3.3] -- cycle;
            \foreach \a in {0,60,...,300} \draw[densely dotted] (o) -- ++(\a:1.1);
            \node[circle,fill=red!70!black,inner sep=1.3pt,label=below:{\(o\)}] at (o) {};
            \node[ctr] (c1) at (2.1,2.9) {};
            \node[ctr] (c2) at (0.9,2.6) {};
            \draw[arc] (c1) -- (c2);
            \node[anchor=north] at (2,-1.9) {(c) radius at least \(\ell\)};
        \end{scope}
    \end{tikzpicture}
    \caption{Disks meeting a side (thick) of length \(\ell\), grouped into (a) singleton cliques, (b) cliques of centers in a common cell, and (c) transitive paths of centers whose disks contain a stabbing point \(o\).}
    \label{fig:cover}
\end{figure}
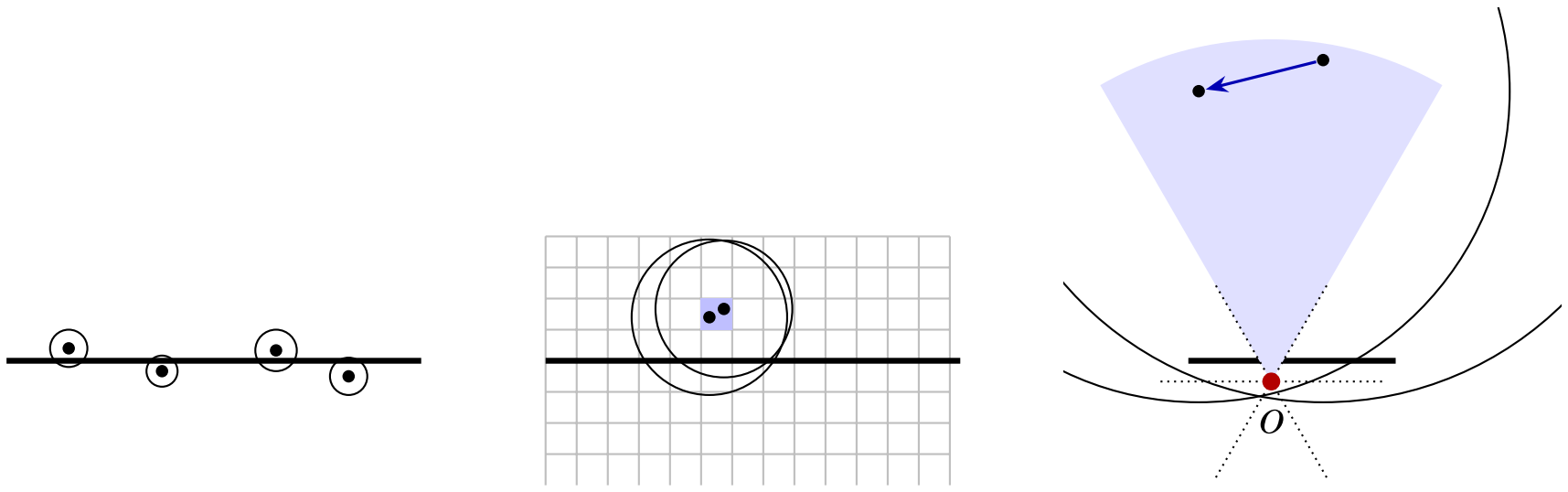

The cover of a region groups the vertices whose disks meet a side of length \(\ell\) by radius: below \(\ell/\lambda\), in \([\ell/\lambda,\ell)\), and at least \(\ell\) (\Cref{fig:cover}). We construct it in \Cref{sec:cover}, which completes the proof of \Cref{lem:division}.

\subsection{Covering the Disks on a Boundary}\label{sec:cover}

We construct the cover of \Cref{lem:division}. Fix a region of the resulting division at scale \(r\) and one side of length \(\ell\) of a defining square.

\paragraph{Radii below \(\ell/\lambda\).}
There are at most \(\lambda\) such disks meeting the side. Use one singleton clique per disk.

\paragraph{Radii in \([\ell/\lambda,\ell)\).}
Group the disks into dyadic radius intervals \([a,2a)\), intersected with \([\ell/\lambda,\ell)\). The centers of disks in such an interval are within distance \(2a\) of the side. The strip of possible centers meets \(O(1+\ell/a)\) square cells of side \(a/2\). Each cell has diameter less than \(a\), so the vertices in the same cell form a bidirected clique. Summing \(O(1+\ell/a)\) over the intervals gives \(O(\lambda)\) cliques.

\paragraph{Radii at least \(\ell\).}
A constant number of points suffice to stab all these disks, that is, each of these disks contains one of the points. To see this, take a point of contact between a disk of radius at least \(\ell\) and the side. The disk contains a disk of radius \(\ell/2\) centered at distance at most \(\ell/2\) from the contact point.\footnote{Move from the contact point toward the center of the disk by \(\ell/2\), or stop at the center if it is closer.} A grid of spacing \(\ell/4\) in the \(\ell\)-neighborhood of the side contains a point of every such disk, and the grid has constant size. Assign each center to one stabbing point contained in its disk, and then to one of six cones of opening angle \(\pi/3\) around that point. In each cone, sorting by decreasing radius gives a transitive path, as shown by An and Oh~\cite[Lemma~10]{an2022reachability} (see also~\cite[Lemma~3]{deberg2023note}). Indeed, if \(p\) and \(q\) lie in a cone of angle \(\pi/3\) at a stabbing point \(o\) and \(\rho_p\ge\rho_q\), then \(|pq|\le\max\{|op|,|oq|\}\le\rho_p\), since \(o\in D_p\cap D_q\).

There are at most eight sides per region. Assigning every covered vertex to one side and one class makes the cover a partition. To construct it, scan the disks, identify a side for each disk, and group the vertices by radius interval and cell, or by stabbing point and cone. A scan of the \(O(\log r)\) radius intervals per vertex and a sort for grouping the vertices and ordering the paths take \(O(n\log n)\) time. This completes the proof of \Cref{lem:division}.

\section{Constructing the Reachability Oracle in Subquadratic Time}\label{sec:preprocessing}

In this section we show that the oracle of \Cref{lem:k-stage} can be constructed in \(O(k^3n^{15/8})\) expected time, including the divisions of \Cref{lem:division}.
We use the sparse spanner of An and Oh~\cite{an2022reachability} as a reachability-preserving subgraph.
The construction uses constant-time operations on quadtree cells: finding the cell of a point at a given level, its parent and children, and the smallest cell containing two given points.

\begin{lemma}[{\cite[Theorem~5]{an2022reachability}}]\label{lem:spanner}
Every transmission graph on \(m\) vertices has the following two subgraphs.
\begin{enumerate}
\item[(i)] A subgraph with \(O(m)\) arcs and the same reachability, constructed in \(O(m\log^3 m)\) time.
\item[(ii)] For every fixed \(\tau>0\), a subgraph \(H\) with \(O_\tau(m)\) arcs and \(d_H\le(1+\tau)d_{\rm len}\), constructed in \(O_\tau(m\log^3 m)\) time.
\end{enumerate}
\end{lemma}

We call the subgraph of part~(i) the \emph{reachability spanner}.

\paragraph{The divisions.}
We build the compressed quadtree of the points in \(O(n\log n)\) time~\cite[Chapter~2]{harpeled2011geometric}. Along a unary chain of the uncompressed quadtree, the number of unassigned points does not change and is below \(r\), so all marks of \Cref{sec:division} occur at nodes of the compressed quadtree. A bottom-up traversal finds the marks and the branching nodes of their compressed tree in \(O(n)\) time per scale. We test a defining square by scanning the disks in \(O(n)\) time. Each initial region and each repair contributes a constant number of squares to test, so one attempt tests \(O(kn/r_i)\) squares at scale \(r_i\). With the repair budget of \Cref{sec:division}, one random shift, including all its repairs up to the restart budget, takes \(O(n\log n+k\sum_{i<k}n^2/r_i)\) time, and a shift is accepted with probability at least \(1/2\). Hence the divisions take \(O(n\log n+k\sum_{i<k}n^2/r_i)\) expected time, including the abandoned attempts. Since \(r_i\ge n^{1/4}\) (\Cref{sec:space}), this is \(O(n\log n+k^2n^{7/4})\).

\paragraph{The oracle.}
Construct the divisions of \Cref{lem:division}. At each scale \(r_i\), we test every region against every target, by checking membership in its outer square and exclusion from its hole, in \(O(kn^2/r_i)\) time. This gives the tuple of regions of every target. Sorting the tuples groups the targets into histories in \(O(kn\log n)\) time.

For a history at stage \(i<k\), construct the cover of its last region, restrict it to the parent graph \(H\), and obtain \(H'\). Build the reachability spanners of \(H\) and \(H'\) by \Cref{lem:spanner}. We need a separate spanner for \(H'\), since the spanner of \(H\) may replace an arc \(u\to v\) of \(H'\) by a path \(u\to p\to v\) through a deleted vertex \(p\). For each transitive path \(\Pi\), contract the strongly connected components of the spanner of \(H\)~\cite{tarjan1972depth}, initialize each component with the minimum and maximum indices of the path vertices it contains, and propagate minima to predecessors and maxima to successors in reverse topological and topological order. This gives all values \(\alpha_\Pi\) and \(\beta_\Pi\) in \(O(n)\) time per path.

To compute \(\sigma\), run one reverse search from each portal in the spanner of \(H'\). This gives the traces as bit vectors of length \(|Z_C|\). Insert the vectors of the exterior vertices into a binary trie and choose one vertex for each distinct vector. This takes \(O(n(1+|Z_C|))\) time, including the assignment of source IDs. Each history at stage \(i\) therefore takes \(O(n\log^3n+n\sqrt{r_i})\) time. By \Cref{lem:histories} and \(r_i\ge n^{1/4}\), the total over these histories is
\[
    O\!\left(\sum_{i<k}\frac{k^2n}{r_i}\bigl(n\log^3 n+n\sqrt{r_i}\bigr)\right)
    =O\bigl(k^3(n^{7/4}\log^3n+n^{15/8})\bigr).
\]

Finally, we fill the terminal tables. Fix a history at stage \(k-1\), with last region \(C\), graph \(H'\), and \(r=r_{k-1}\). For each of its \(O(r^2)\) source IDs \(u\) and each target \(t\in C\) present in \(H'\), we need to decide whether \(u\reach_{H'}t\). If \(u\) is exterior, by part~(2) of \Cref{lem:source-reduction}, this holds if and only if some portal reachable from \(u\) reaches \(t\). If \(u\) is interior, a path from \(u\) to \(t\) in \(H'\) either stays in \(C\), or it has a last arc \(x\to y\) with \(x\notin C\) and \(y\in C\). In the second case, \(x\) lies in a restricted clique as in the proof of part~(2), and the path can be rerouted through its portal. So \(u\reach_{H'}t\) if and only if \(u\reach_{H'[C]}t\) or some portal reachable from \(u\) reaches \(t\).

The portals reachable from each source are known from the computation of \(\sigma\). One forward search from each portal in the spanner of \(H'\) gives the portals that reach each target, in \(O(n|Z_C|)\) time, which the bound above already covers. Intersecting the two bit vectors of length \(|Z_C|=O(\sqrt r)\) decides whether a source reaches a target through a portal.
For an interior source, we combine this with its reachability in \(H'[C]\), computed below.
Every target has exactly one history at stage \(k-1\), and there it is compared with \(O(r^2)\) source IDs.
This takes \(O(r^{5/2})\) time per target and \(O(nr^{5/2})\) time in total. By~\eqref{eq:scales}, \(a_{k-1}=2^{k-2}/(2^k-1)\le1/3\), so this is \(O(n^{11/6})\). For the interior sources, we build the reachability spanner of \(H'[C]\) and search from each of its \(O(r)\) vertices, in \(O(r^2\log^3 n)\) time per history, and \(O(k^2nr\log^3 n)\) time in total by \Cref{lem:histories}. Altogether, the construction takes \(O(k^3n^{15/8})\) expected time. Every accepted division gives the stated space and worst-case query time, so only the construction time is in expectation.

\section{Planar Representations}\label{sec:planar}

In this section we prove \Cref{thm:planar-threshold}. Recall that Kaplan et al.~\cite[Lemma~4.1]{kaplan2020reachability} construct a planar representation with \(O(n)\) vertices for radius ratio below \(\sqrt3\), and hence at most \(\sqrt3\) (\Cref{sec:intro-planar}).
For larger ratios, we build a transmission graph that simulates a drawing of \(K_{3,3}\) with one crossing, and then repeat the Hanani--Tutte argument of \Cref{thm:vc}.

\planarthreshold*

\begin{proof}
First, we construct the transmission graph. Fix a drawing of \(K_{3,3}\) with polygonal edges and exactly one crossing (\Cref{fig:gadget}\textbf{(c)}). The two crossing edges \(e_h\) and \(e_v\) are independent. After a homeomorphism of the plane and a scaling, we may assume the following, where \(M=10L\).
\begin{enumerate}
    \item The crossing is at the origin, every vertex is at distance more than \(3M\) from it, and distinct vertices are at distance more than \(3M\). The points of \(e_h\) and \(e_v\) within distance \(M\) of the origin form the segments \([-M,M]\times\{0\}\) and \(\{0\}\times[-M,M]\), respectively, and no other edge comes within distance \(M\) of the origin.
    \item At every vertex \(w\), the portion of each incident edge \(e\) within distance \(M\) of \(w\) is a straight segment, the \emph{final segment} of \(e\) at \(w\). The three final segments at \(w\) meet at angles \(2\pi/3\), and no edge that is not incident to \(w\) comes within distance \(M\) of \(w\).
    \item Two points on different edges, or a vertex and a point on an edge not incident to it, are at distance more than \(2L\), unless both points are within distance \(M\) of the origin, or the two edges share an endpoint and both points are within distance \(M\) of it.
\end{enumerate}
For each vertex \(w\) of \(K_{3,3}\), put a \emph{terminal} at \(w\) with radius one. Let \(T\) be the set of the six terminals. For each edge \(e\), put a chain \(W_e\) of points along \(e\) as follows. On the final segment of \(e\) at a vertex \(w\), put points at distances \(L,L+1,\ldots,M\) from \(w\), where the point at distance \(L\) has radius \(L\). On \(e_h\), put points with radius \(L\) at \((\pm L/2,0)\) and points at \((\pm(L/2+j),0)\) for integers \(1\le j\le M-L/2\). On \(e_v\), put points at \((0,\pm(1/2+j))\) for integers \(0\le j\le M-1/2\). Elsewhere, put points along \(e\) so that consecutive points are at distance at most one. All points without a stated radius have radius one. Every radius is one or \(L\).

\begin{figure}[t]
    \centering
    \begin{tikzpicture}[x=0.65cm,y=0.65cm,
        point/.style={circle,fill=black,inner sep=1.2pt},
        big/.style={circle,fill=red!70!black,inner sep=1.7pt},
        arc/.style={-{Stealth[length=1.8mm]},semithick,blue!70!black}]
        \draw[gray] (-3.5,0) -- (3.5,0);
        \draw[gray] (0,-2.8) -- (0,2.8);
        \foreach \x in {-3,-2,2,3} \node[point] at (\x,0) {};
        \foreach \y in {-2.5,-1.5,-0.5,0.5,1.5,2.5} \node[point] at (0,\y) {};
        \node[big,label=below left:{\(p\)}] (p) at (-1,0) {};
        \node[big,label=below right:{\(q\)}] (q) at (1,0) {};
        \node[above right=-1pt] at (0,0.5) {\(v\)};
        \node[below right=-1pt] at (0,-0.5) {\(u\)};
        \draw[densely dotted,red!70!black] (-1,0) circle[radius=2];
        \draw[densely dashed,gray] (0,0.5) circle[radius=1];
        \foreach \t in {p,q} {
            \draw[arc] (\t) -- (0,0.5);
            \draw[arc] (\t) -- (0,-0.5);
        }
        \node at (-3.9,0) {\(e_h\)};
        \node at (0,3.15) {\(e_v\)};
        \node at (0,-3.4) {(a)};
        \begin{scope}[shift={(7.6,0)}]
            \node[circle,draw=black,fill=white,inner sep=1.5pt,label=left:{\(w\)}] (w) at (0,0) {};
            \foreach \a in {90,210,330} {
                \draw[gray] (\a:0.25) -- (\a:3.2);
                \node[big] (b\a) at (\a:2) {};
                \foreach \d in {3} \node[point] at (\a:\d) {};
                \draw[arc] (b\a) -- (w);
            }
            \node at (0,-3.4) {(b)};
        \end{scope}
        \begin{scope}[shift={(13.2,0)},
            term/.style={circle,draw=black,fill=white,inner sep=1.5pt}]
            \foreach \n/\a in {v1/0,u1/60,v3/120,u3/180,v2/240,u2/300} \coordinate (\n) at (\a:1.6);
            \draw[gray,semithick] (v1) -- (u1) -- (v3) -- (u3) -- (v2) -- (u2) -- (v1);
            \draw[gray,semithick] (u2) .. controls (3.3,-2.5) and (1.6,3.6) .. (v3);
            \draw[very thick,black] (u3) -- (v1);
            \draw[very thick,black] (u1) -- (v2);
            \foreach \n in {v1,u1,v3,u3,v2,u2} \node[term] at (\n) {};
            \node[below=1pt] at (0.65,-0.05) {\(e_h\)};
            \node[right=1pt] at (0.4,0.7) {\(e_v\)};
            \node at (0,-3.4) {(c)};
        \end{scope}
    \end{tikzpicture}
    \caption{The gadget for \(L=2\). (a) The crossing of \(e_h\) and \(e_v\), with the disks of \(p\) (dotted) and \(v\) (dashed).
    Points of radius \(L\) are red.
    (b) A terminal \(w\).
    (c) A drawing of \(K_{3,3}\) with one crossing.}
    \label{fig:gadget}
\end{figure}
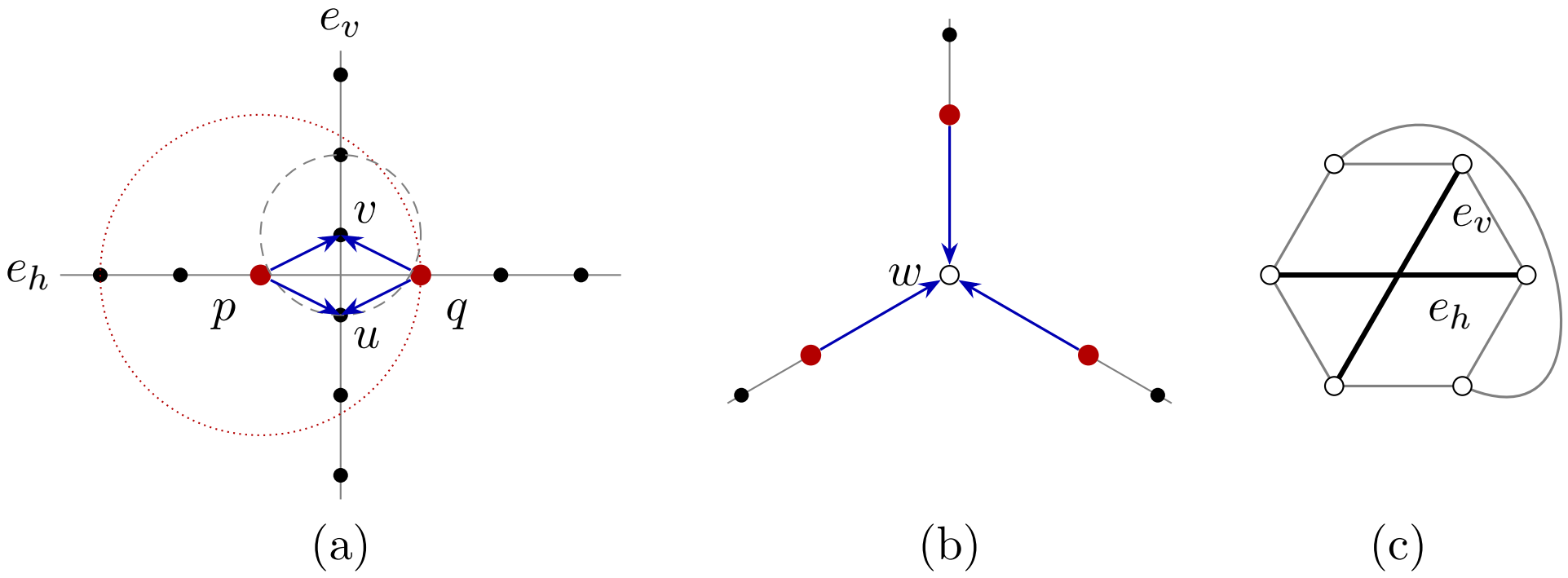 

Consecutive points of a chain are at distance at most one except for the pair at \((\pm L/2,0)\), whose two points are at distance \(L\) apart and both have radius \(L\). Thus each chain is strongly connected. The point at distance \(L\) from \(w\) has an arc to the terminal at \(w\) (\Cref{fig:gadget}\textbf{(b)}). Every chain point is at distance at least \(L>1\) from every terminal, so the terminals have no outgoing arcs.
We show that the only arcs between different chains go from \(W_{e_h}\) to \(W_{e_v}\). Points on the final segments at a common vertex \(w\) at distances \(a,b\ge L\) from \(w\) are at distance \(\sqrt{a^2+ab+b^2}\ge\sqrt3L>L\). Near the origin (\Cref{fig:gadget}\textbf{(a)}), the points \((\pm L/2,0)\) are at distance \(\sqrt{L^2+1}/2<L\) from \((0,\pm1/2)\), so \(W_{e_h}\) has arcs to \(W_{e_v}\). Every point of \(W_{e_v}\) has distance at least \(\sqrt{L^2+1}/2>1\) to every point of \(W_{e_h}\), since \(L>\sqrt3\). The other points of \(W_{e_h}\) have radius one and distance at least \(L/2+1>1\) to \(W_{e_v}\). All other pairs of points on different edges are at distance more than \(2L\).
Hence, for every point \(x\in W_e\),
\begin{equation}\label{eq:gadget-traces}
    R^{\mathrm{out}}_G(x)\cap T=
    \begin{cases}
        \text{the endpoints of } e_h \text{ and } e_v, & e=e_h,\\
        \text{the endpoints of } e, & e\neq e_h.
    \end{cases}
\end{equation}

Second, we show that \(G\) has no planar representation. Suppose that \(D\) is one, and fix a plane embedding of \(D\) with polygonal arcs. For every edge \(e=ww'\) of \(K_{3,3}\), choose a point \(x_e\in W_e\) and paths in \(D\) from \(x_e\) to the terminals at \(w\) and at \(w'\). The union of their drawings is connected and contains a simple polygonal arc \(\gamma_e\) from \(w\) to \(w'\). We draw the edge \(e\) along \(\gamma_e\). This arc contains no other terminal, since a vertex of a path to a terminal reaches that terminal, and every terminal is a sink in \(G\).

Let \(e\) and \(f\) be independent edges of \(K_{3,3}\). The arcs \(\gamma_e\) and \(\gamma_f\) are disjoint. Indeed, a common point lies on the drawing of a vertex or an arc of \(D\) used by both, so a path from \(x_e\) and a path from \(x_f\) have a common vertex \(z\). Then \(x_e\) reaches the endpoint of \(f\) at the end of the second path, and \(x_f\) reaches the endpoint of \(e\) at the end of the first path. At most one of \(e,f\) is \(e_h\), so we may assume that \(f\neq e_h\). By~\eqref{eq:gadget-traces}, \(x_f\) reaches only the endpoints of \(f\), and hence not the endpoint of \(e\), a contradiction. The strong Hanani--Tutte theorem (\Cref{lem:hanani-tutte}) then implies that \(K_{3,3}\) is planar, a contradiction.
\end{proof}

\section{Few Unsafe Crossings}\label{sec:unsafe}

In this section we prove \Cref{thm:unsafe} and \Cref{cor:outliers}.
Until the proof of \Cref{cor:outliers}, no three points of \(P\) are collinear.
Two arcs \(a\to b\) and \(c\to d\) of a transmission graph \(H\) \emph{cross} if their segments are distinct and their relative interiors meet. Such a pair is \emph{safe} if \(a\reach d\) and \(c\reach b\) in the subgraph of \(H\) induced by \(\{a,b,c,d\}\), and \emph{unsafe} otherwise.

\begin{figure}[t]
    \centering
    \begin{tikzpicture}[x=0.8cm,y=0.8cm,
        pt/.style={circle,fill=black,inner sep=1.2pt},
        arc/.style={-{Stealth[length=2mm]},semithick},
        bad/.style={-{Stealth[length=2mm]},semithick,red!70!black}]
        \foreach \i/\dx/\lab in {0/0/(a),1/5.5/(b)} {
            \begin{scope}[shift={(\dx,0)}]
                \node[pt,label=left:{\(a\)}] (a\i) at (0,0) {};
                \node[pt,label=right:{\(b\)}] (b\i) at (3.2,0) {};
                \node[pt,label=left:{\(c\)}] (c\i) at (1.6,0.8) {};
                \node[pt,label=right:{\(d\)}] (d\i) at (1.6,-0.8) {};
                \node at (1.6,-1.6) {\lab};
            \end{scope}
        }
        \draw[arc] (a0) -- (b0);
        \draw[arc] (c0) -- (d0);
        \begin{scope}[shift={(5.5,0)}]
            \node[circle,draw=black,fill=white,inner sep=1.2pt,label={[label distance=-1pt]above left:{\(x\)}}] (xx) at (1.6,0) {};
            \draw[arc] (a1) -- (xx);
            \draw[bad] (xx) -- (b1);
            \draw[bad] (c1) -- (xx);
            \draw[arc] (xx) -- (d1);
        \end{scope}
        \begin{scope}[shift={(10.5,-0.3)},
            sup/.style={-{Stealth[length=2mm]},gray},
            path/.style={-{Stealth[length=2mm]},thick,blue!70!black}]
            \coordinate (P1) at (0,0); \coordinate (Q1) at (3.2,1.0);
            \coordinate (P2) at (1.0,1.4); \coordinate (Q2) at (2.4,-0.9);
            \coordinate (P3) at (1.0,-0.9); \coordinate (Q3) at (3.73,0.595);
            \coordinate (X1) at (1.556,0.486); \coordinate (X2) at (2.05,-0.325);
            \draw[sup] (P1) -- (Q1);
            \draw[sup] (P2) -- (Q2);
            \draw[sup] (P3) -- (Q3);
            \draw[path] (P1) -- (X1) -- (X2) -- (Q3);
            \foreach \p/\n/\pos in {P1/p_1/left,Q1/q_1/above,P2/p_2/left,Q2/q_2/below,P3/p_3/left,Q3/q_3/right} \node[pt,label=\pos:{\(\n\)}] at (\p) {};
            \foreach \p/\n/\pos in {X1/x_1/above,X2/x_2/left} \node[circle,draw=black,fill=white,inner sep=1.2pt,label={[label distance=-1pt]\pos:{\(\n\)}}] at (\p) {};
            \node at (1.6,-1.3) {(c)};
        \end{scope}
    \end{tikzpicture}
    \caption{(a) An unsafe pair of crossing arcs, with \(\rho_a=|ab|\), \(\rho_c=|cd|\), and small radii at \(b,d\), so \(c\) does not reach \(b\). (b) Planarizing the crossing creates the path \(c\to x\to b\) (red). (c) A path of \(\widetilde H\) (blue) with \(k=3\) supporting arcs.}
    \label{fig:unsafe}
\end{figure}
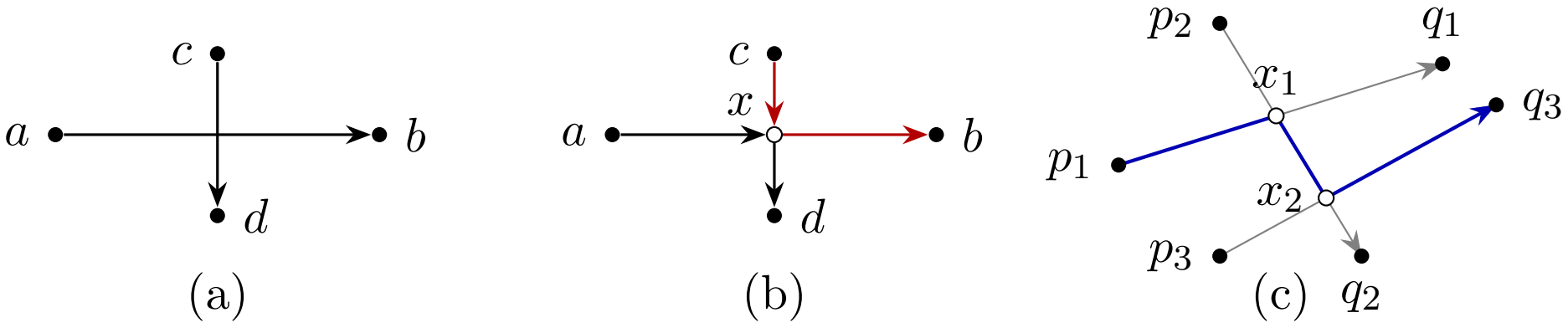

The \emph{planarization} of \(H\), introduced by Kaplan et al.~\cite{kaplan2020reachability}, makes each crossing point a new vertex and subdivides each segment at the crossing points on it, keeping the directions of its arcs (\Cref{fig:unsafe}).
The result is a planar digraph \(\widetilde H\) with \(V(H)\subseteq V(\widetilde H)\). Every path in \(H\) is a path in \(\widetilde H\) after subdividing its arcs.

\begin{lemma}[Safe planarization]\label{lem:safe-planarization}
Let \(H\) be a transmission graph with no three collinear vertices. If every crossing pair of arcs is safe, then \(p\reach_{\widetilde H}q\iff p\reach_H q\) for all \(p,q\in V(H)\).
\end{lemma}

\begin{proof}
This is \cite[Lemma~4.6]{kaplan2020reachability}, proved there for radius ratio below \(\sqrt3\). Each arc of \(\widetilde H\) lies on an arc of \(H\), its \emph{supporting arc}. The proof takes a pair \(p,q\) with \(p\reach_{\widetilde H}q\) but not \(p\reach_H q\), and a path of \(\widetilde H\) from \(p\) to \(q\) that changes its supporting arc the fewest times, over all such pairs. Let \(p_1q_1,\ldots,p_kq_k\) be the supporting arcs in the order of the path, so \(p_1=p\) and \(q_k=q\). The path changes from \(p_iq_i\) to \(p_{i+1}q_{i+1}\) at their crossing point \(x_i\), so it may turn at several crossings before it reaches \(q\) (\Cref{fig:unsafe}\textbf{(c)}). The proof shows that such a path cannot exist. It uses the ratio bound only through~\cite[Lemma~4.5]{kaplan2020reachability}, which states that every pair of crossing arcs is safe. It applies this lemma only to crossing pairs of supporting arcs, which are arcs of \(H\), at three places:
\begin{itemize}
    \item the pair \(p_1q_1,p_2q_2\), to show that \(k\ge3\),
    \item the same pair, to show that one of \(p_1p_2,q_1p_2,p_1q_2,q_1q_2\) is an arc, and
    \item the pair of \(p_3q_3\) with \(p_1q_1\), \(p_1q_2\), or \(q_1q_2\), for \(k=3\) in Cases~1 and~2 of their proof.
\end{itemize}
The remaining steps use only that the segments of the arcs of a vertex lie in its disk. Hence the proof applies verbatim under our assumption.
\end{proof}

\unsafecrossings*

\begin{proof}
Let \(X\) be the union of a maximal family of pairwise vertex-disjoint sets \(\{a,b,c,d\}\) of endpoints of unsafe pairs. Every set in the family contains a different vertex of a minimum vertex set that contains an endpoint of every unsafe pair, so \(|X|\le4\kappa\). Unlike a minimum such set, \(X\) is found greedily in polynomial time. By maximality, every unsafe pair has an endpoint in \(X\).

First, consider the paths that avoid \(X\). Let \(G'=G-X\). Every crossing pair of \(G'\) is a crossing pair of \(G\) with no endpoint in \(X\), so it is safe. By \Cref{lem:safe-planarization}, the planar digraph \(\widetilde{G'}\) has the reachability of \(G'\) on \(V(G')\). It has \(N=O(n^4)\) vertices, since \(G'\) has fewer than \(n^2\) arcs. Thorup~\cite{thorup2004compact} gave reachability labels of \(O(\log N)\) words per vertex of a planar digraph, so that a query is answered from the labels of its two endpoints. We store these labels only for the vertices of \(G'\), which takes \(O(n\log n)\) space, and a query reads them in \(O(\log n)\) time.

If the radius ratio is at most \(C\), we first sparsify \(G'\) as in~\cite[Lemma~4.3]{kaplan2020reachability}. Use a grid of cells of side \(\rho_{\min}/\sqrt2\), where \(\rho_{\min}\) is the smallest radius in \(G'\). The points of a cell form a bidirected clique, and every arc joins two cells at distance \(O(C\rho_{\min})\). Keep a bidirected Euclidean minimum spanning tree in every cell and one arc for every ordered pair of cells joined by an arc of \(G'\). The resulting subgraph \(S\) has the reachability of \(G'\), \(O_C(n)\) arcs, and \(O_C(n)\) crossings, by the proof of~\cite[Lemma~4.3]{kaplan2020reachability} with \(O(C^2)\) cells in each neighborhood. The planar digraph \(\widetilde{S}\) has \(O_C(n)\) vertices. Every crossing point of \(S\) is a crossing point of \(G'\), so every arc of \(\widetilde{S}\) is a path in \(\widetilde{G'}\). Thus, for vertices \(p,q\) of \(G'\),
\[
    p\reach_{G'}q\;\Rightarrow\;p\reach_{S}q\;\Rightarrow\;p\reach_{\widetilde{S}}q\;\Rightarrow\;p\reach_{\widetilde{G'}}q\;\Rightarrow\;p\reach_{G'}q,
\]
where the last step is \Cref{lem:safe-planarization}. We store the linear-space oracle of Holm, Rotenberg, and Thorup~\cite{holm2015planar} for \(\widetilde{S}\), which has constant query time.

Second, consider the paths that meet \(X\). For a vertex \(p\), let \(A_p=R^{\mathrm{out}}_G(p)\cap X\) and \(B_p=R^{\mathrm{in}}_G(p)\cap X\). By \Cref{thm:vc}, there are \(O(\kappa^4)\) distinct sets \(A_p\) and \(O(\kappa^4)\) distinct sets \(B_p\). We store an identifier of \(A_p\) and of \(B_p\) for every vertex \(p\), and a table that records, for every pair of identifiers, whether the two sets intersect. This takes \(O(n+\kappa^8)\) space.

A query \(\pair{s,t}\) returns yes if \(A_s\cap B_t\neq\emptyset\). Otherwise, it returns no if \(s\in X\) or \(t\in X\), and it returns the answer of the oracle for \(G'\) if both endpoints are in \(G'\). A path from \(s\) to \(t\) either contains a vertex \(x\in X\), and then \(x\in A_s\cap B_t\), or it is a path in \(G'\). Conversely, a vertex in \(A_s\cap B_t\) gives a path from \(s\) to \(t\). Apart from the oracle for \(G'\), the query takes constant time.

All steps take polynomial time. The unsafe pairs are found by testing all pairs of arcs, and the sets \(A_p\) and \(B_p\) follow from the transitive closure of \(G\).
\end{proof}

\outliers*

\begin{proof}
Sort the radii and find, with a sliding window, a largest set of points whose radii are within a ratio below \(\sqrt3\) of each other. Let \(X\) be the remaining at most \(h\) points. The graph \(G-X\) has radius ratio below \(\sqrt3\).
Increasing its radii by a small common amount and then moving its points slightly changes no arc and keeps the ratio below \(\sqrt3\), so we may assume that no three of its points are collinear.
Thus Kaplan et al.~\cite[Theorem~4.2]{kaplan2020reachability} give an oracle for it with \(O(n)\) space and constant query time. The paths that meet \(X\) are handled as in the second part of the proof of \Cref{thm:unsafe}, with \(O(n+h^8)\) space. A query combines the two parts as there.
\end{proof}

\section{Approximate Distance Oracles}\label{sec:distance}

In this section we prove \Cref{thm:hop-distance,thm:length-distance}. As explained in \Cref{sec:overview}, the source replacement of \Cref{sec:source-reduction} does not preserve distances. We therefore use one geometric division and store distances to and from the cover of each region.

\subsection{Hop Distance}

\hopdistance*

Cliques cost at most one extra hop.
Transitive paths use the path indices of de Berg~\cite{deberg2023note}.
Write \(d=d_{\rm hop}\).
We first give a search procedure for an induced subgraph and then use it to compute distances to all prefixes of a transitive path.

\begin{lemma}[Hop distances with initial costs]\label{lem:hop-search}
For \(A\subseteq P\), let \(H\) be \(G[A]\) or its reverse, and give each \(v\in A\) an initial cost \(b(v)\in\mathbb{Z}_{\ge0}\cup\{\infty\}\). All values \(\min_{v\in A}(b(v)+d_H(v,w))\), for \(w\in A\), can be computed in \(O(|A|\log^5 n)\) time.
\end{lemma}

\begin{proof}
Initialize Dijkstra's algorithm with the costs \(b\). When a vertex \(v\) is settled, report its out-neighbors from the set of vertices that have not yet received an offer through an arc. For each reported \(w\), decrease its tentative distance if the offer improves it, and delete \(w\) from the reporting set. Also delete each settled vertex from the set if it is still present. All arcs have unit length and vertices are settled in order of distance, so every later offer to \(w\) is at least as large as its first one. Thus these deletions preserve the distances.

In \(G[A]\) we find a point of the reporting set in \(D_v\) by minimizing \(|wv|^2\) over the set. In the reverse graph we find a disk containing \(v\) by minimizing \(|wv|^2-\rho_w^2\). Subtracting the common term \(|v|^2\) gives a plane for each \(w\) in either case. The dynamic lower envelope of planes of Kaplan et al.~\cite[Theorem~7.8]{kaplan2020dynamicvoronoi} supports insertions in \(O(\log^3 n)\) amortized time, deletions in \(O(\log^5 n)\) amortized time, and queries in \(O(\log^2 n)\) time. Each successful query deletes one vertex, and there is at most one unsuccessful query per settled vertex. So there are \(O(|A|)\) operations in total.
\end{proof}

\begin{lemma}[Distances to prefixes]\label{lem:prefix-distances}
Let \(p_1,\ldots,p_h\) be distinct vertices, and let \(0<\delta\le1\). For every \(u\), the function \(M_j(u)=\min_{i\le j}d(u,p_i)\) on \(1\le j\le h\) can be represented by intervals, each with an integer or infinite estimate \(z\) satisfying
\[
    M_j(u)\le z\le(1+\delta)M_j(u)
\]
throughout the interval. The intervals cover all indices for each \(u\).
The intervals of all vertices number \(O(\delta^{-1}n\log^3 n)\).
They can be constructed for all vertices in \(O(\delta^{-1}n\log^8 n)\) time. The same bound holds for distances from suffixes, \(\min_{i\ge j}d(p_i,u)\).
\end{lemma}

\begin{proof}
Run a search in the reverse graph, activating \(p_i\) as a source of cost zero at index \(i\). The distance to \(u\) at index \(j\) is \(M_j(u)\). We adapt the offline incremental shortest-path algorithm of G{\'o}rkiewicz and Karczmarz~\cite[Section~6]{gorkiewicz2025incremental} to this sequence of sources.

A recursive call on \([j,j']\) uses a set \(A\) of remaining vertices and an initial cost \(b(v)\) for each \(v\in A\).
At index \(i\), each active source in \(A\) starts at cost zero and each other vertex \(v\) starts at cost \(b(v)\). Write \(d_i(v)\) for the resulting distance in the reverse of \(G[A]\). The root uses all vertices with \(b(v)=\infty\). Compute \(d_j\) and \(d_{j'}\) by \Cref{lem:hop-search}. When \(j'-j\le1\), record the endpoint values and stop.

Put \(\mu=1+\lceil\log_2 n\rceil\) and \(\xi=\delta/(2\mu)\).
Let \(F\) consist of the vertices for which \(d_j(v)\le(1+\xi)d_{j'}(v)\). For \(v\in F\), record \(d_j(v)\) on the whole interval. For each \(w\in A\setminus F\), keep its initial cost or lower it to the smallest \(d_j(v)+1\) over arcs \(v\to w\) from \(F\) in the search graph. Process the vertices of \(F\) in increasing order of \(d_j(v)\), reporting and deleting their neighbors from \(A\setminus F\) as in \Cref{lem:hop-search}. This computes all new costs in \(O(|A|\log^5 n)\) time. Recurse on \([j,m]\) and \([m,j']\), where \(m=\lfloor(j+j')/2\rfloor\), using the same remaining vertices and costs in both calls.

For \(i\in[j,j']\) and \(v\in F\), monotonicity gives
\[
    d_i(v)\le d_j(v)\le(1+\xi)d_{j'}(v)\le(1+\xi)d_i(v).
\]
Let \(d'_i(w)\) be the distance after removing \(F\). Each new initial cost is the cost of a walk available by index \(j\), so \(d'_i(w)\ge d_i(w)\). To bound \(d'_i(w)\) from above, take a shortest path to \(w\) at index \(i\), whose cost includes the initial cost of its first vertex.
 If it avoids \(F\), the path survives. Otherwise let \(v\) be its last vertex in \(F\). The new initial cost at the next vertex is at most \(d_j(v)+1\), and the rest of the path survives. Hence \(d'_i(w)\le(1+\xi)d_i(w)\). At \(i=j\) the replaced prefix has its exact cost, so \(d'_j(w)=d_j(w)\). Each level costs at most one factor \(1+\xi\), including the level at which an estimate is recorded. Since \((1+\xi)^\mu\le e^{\delta/2}\le1+\delta\), every recorded estimate has the claimed accuracy.

To bound the work, fix a vertex \(v\). All finite distances in the recursion are at most \(2n\) by the accuracy bound. For positive finite \(x\), put \(g(x)=1+\lfloor\log_{1+\xi}x\rfloor\), and set \(g(0)=0\) and \(g(\infty)=g(2n)+1\). A call that passes \(v\) to its children has gap \(g(d_j(v))-g(d_{j'}(v))\ge1\). The two child gaps sum to \(g(d'_j(v))-g(d'_{j'}(v))\), since their midpoint values agree. This sum is at most the parent gap, by equality at \(j\) and \(d'_{j'}(v)\ge d_{j'}(v)\). Thus at any depth at most \(g(\infty)=O(\xi^{-1}\log n)=O(\delta^{-1}\log^2 n)\) calls pass \(v\) to their children. Every appearance below the root comes from such a call at the preceding depth. There are \(O(\log n)\) depths, so each vertex appears \(O(\delta^{-1}\log^3 n)\) times and has this many interval records. Summing over vertices proves the count and the time bound. For suffixes, activate \(p_h,\ldots,p_1\) in the forward graph.
\end{proof}

\begin{proof}[Proof of \Cref{thm:hop-distance}]
Construct a division at scale \(r\) using \Cref{lem:division}. For each region \(C\), store the distances in the subgraph induced by its vertices. A query with \(t\in C\) uses the local distance as a candidate whenever \(s\in C\), and checks the cover of \(C\) for every source \(s\). If a shortest path to \(t\) lies in \(C\), the local candidate is exact. Otherwise the path enters \(C\) along an arc whose tail belongs to its cover.

For each bidirected clique \(K\) in the cover, store \(\min_{x\in K}d(u,x)\) for every source \(u\), and \(\min_{x\in K}d(x,v)\) for every target \(v\in C\).
The candidate for \(K\) is \(\min_{x\in K}d(s,x)+1+\min_{x\in K}d(x,t)\).
This value upper bounds \(d(s,t)\), since the two minimizing vertices are equal or joined by an arc in the required direction. If a shortest path meets \(K\) at \(x\), its prefix and suffix at \(x\) show that the value is at most \(d(s,t)+1\).

For a transitive path \(\Pi=(p_1,\ldots,p_h)\), use the path indices of de Berg~\cite[Lemmas~6 and~7]{deberg2023note} with the estimates of \Cref{lem:prefix-distances}. Let \(\delta=\eps/3\). The budgets are zero and the integers \(\lfloor(1+\delta)^j\rfloor\) for \(0\le j\le\lceil\log_{1+\delta}(2n)\rceil\). For a source \(s\) and budget \(a\), store the smallest left endpoint of a prefix interval for \(s\) with estimate at most \(a\). For \(t\in C\) and budget \(b\), store the largest right endpoint of a suffix interval for \(t\) with estimate at most \(b\). With \(O(\delta^{-1}\log n)\) budgets, scanning the records once per budget takes \(O(\delta^{-2}n\log^4 n)=O_\eps(n\log^4 n)\) time per path.
A stored source index ends an eligible prefix, and a stored target index starts an eligible suffix.
In both cases, the vertex that witnesses the budget can have a different index.

For example, if the distances from \(s\) to \(p_1,\ldots,p_4\) are \(5,6,2,3\), the prefix minima are \(5,5,2,2\). For the budget two, the stored index is three, and the prefix of length four is also within the budget, through the same witness \(p_3\).

If the two stored indices satisfy \(j\le k\), use the candidate \(a+1+b\). There is an \(i\le j\) with \(d(s,p_i)\le a\) and an \(i'\ge k\) with \(d(p_{i'},t)\le b\). Since \(i\le i'\), at most one hop joins these witnesses. Conversely, suppose a shortest path meets \(\Pi\) at \(p_q\). At \(q\), the prefix and suffix estimates are at most \((1+\delta)d(s,p_q)\) and \((1+\delta)d(p_q,t)\), respectively. Round the two integer estimates up to budgets \(a,b\). Rounding a positive integer up to a budget costs a factor at most \(1+\delta\). The stored indices satisfy \(j\le q\le k\), so
\[
    a+1+b\le(1+\delta)^2d(s,t)+1\le(1+\eps)d(s,t)+1.
\]
The query returns the minimum of the local, clique, and path candidates, or \(\infty\) if none is finite. The indices are monotone in the budgets, so scanning the two budget lists in opposite directions finds the minimum feasible sum in \(O(\eps^{-1}\log n)\) time per path.

The local tables take \(O(nr)\) space. Each of the \(O(n/r)\) regions needs \(O(n(\sqrt r+\eps^{-1}\log n))\) further space. A query inspects \(O(\sqrt r)\) cliques and \(O(1)\) paths. Taking \(r=\lceil n^{2/3}\rceil\) gives the claimed space and query bounds.

For stretch \(4/3\), first answer distances at most two exactly using \Cref{lem:two-hops}. For the remaining pairs use \(\eps=1/12\). At distance three the bound is \(17/4\), so the integer answer is at most four. For every integer \(x\ge4\), we have \(13x/12+1\le 4x/3\). The two-hop test takes \(O(\log^4 n)\) query time and fits in the same space.

For construction, one search per local source in its induced graph takes \(O(nr\log^5 n)\) time in total by \Cref{lem:hop-search}. For each clique, two searches in the full graph, one in each direction with all clique vertices at cost zero, give both sets of minima. There are \(O(n/\sqrt r)\) cliques over all covers, so these searches take \(O((n^2/\sqrt r)\log^5 n)\) time. The \(O(n/r)\) transitive paths take \(O_\eps((n^2/r)\log^8 n)\) time by \Cref{lem:prefix-distances}, which also covers the expected construction time of the division and its covers. Substituting \(r=\lceil n^{2/3}\rceil\) gives \(O_\eps(n^{5/3}\log^5 n)\) expected time, including the two-hop oracle when required.
\end{proof}

It remains to prove the two-hop oracle used for stretch \(4/3\).

\begin{lemma}[Two-hop queries]\label{lem:two-hops}
There is an oracle that decides whether \(d_{\rm hop}(s,t)\le2\) and, if so, returns the exact distance. It uses \(O(n^{5/3})\) space, answers queries in \(O(\log^4 n)\) worst-case time, and can be constructed in \(O(n^{5/3}\log n)\) time.
\end{lemma}

\begin{proof}
An intermediate point \(p\) witnesses \(d_{\rm hop}(s,t)\le2\) precisely when \(p\in D_s\) and \(t\in D_p\). We express \(P\cap D_s\) as the union of \(O(\log n)\) sets from a family shared by all sources. For each such set \(U\) we store the union of the disks \(D_p\) for \(p\in U\). It then suffices to locate \(t\) in the disk unions for \(s\).

Lift each source \(s\) to \(\hat s=(s_x,s_y,\rho_s^2-|s|^2)\), and associate with each point \(p\) the plane \(h_p\) given by \(z=|p|^2-2p_x x-2p_y y\). Then \(p\in D_s\) if and only if \(\hat s\) lies above \(h_p\), since \(\rho_s^2\ge|ps|^2\) is equivalent to \(\rho_s^2-|s|^2\ge|p|^2-2p_xs_x-2p_ys_y\).

Take \(q=\lceil n^{1/3}\rceil\) and construct Chazelle's hierarchical cutting of the \(n\) planes~\cite[Section~3]{chazelle1993cutting}. Its parameters \(a\) grow by a constant factor from \(1\) to \(\Theta(q)\). At parameter \(a\), the cells are \(O(a^3)\) simplices with disjoint interiors covering \(\RR^3\), and each of them is \emph{crossed} by \(O(n/a)\) planes, that is, these planes meet its interior. Assign to each child cell \(\Delta\) the points whose planes cross its parent, do not cross \(\Delta\), and lie below \(\Delta\).

For each source \(s\), store the path of cells containing \(\hat s\) and one additional set consisting of the points \(p\in D_s\) whose planes still cross its leaf. A plane below \(\hat s\) either stops crossing on this path, in which case its point enters the set of the first such cell, or it contributes to the additional set at the leaf. Thus the sets for \(s\) partition \(P\cap D_s\). We sort every set by vertex ID.
Every point \(p\) is also a source, so \(t\in D_p\) if and only if \(t\) lies in one of the \(O(\log n)\) sets of \(p\).
Hence \(t\in D_p\) can be tested from vertex IDs alone in \(O(\log^2 n)\) time, by binary search in these sets.

Each cell at parameter \(a\) receives at most \(O(n/a)\) points from its parent's crossing list. Summing \(O(na^2)\) over the levels and adding at most \(O(n/q)\) points per source at the leaves gives total set size
\[
    O(nq^2+n^2/q)=O(n^{5/3}).
\]
The cutting and its crossing lists take \(O(nq^2)\) time to construct. Each parent has \(O(1)\) children, so a scan of the parent lists and a scan of each source's leaf list construct the sets in \(O(nq^2+n^2/q)\) time.

For a set of \(m\) points, the boundary of its disk union consists of \(O(m)\) circular arcs~\cite{kedem1986union} and can be constructed in \(O(m\log(2m))\) time from the power diagram of the disks~\cite{aurenhammer1988improved}. Split the arcs at their \(x\)-extrema and store the persistent search tree of Sarnak and Tarjan~\cite{SarnakT86} for their vertical order. This takes \(O(m)\) space, and a membership test makes \(O(\log(2m))\) comparisons. To use only vertex IDs, every point stores the ranks of its two coordinates among all points. Within a vertical slab, the order of \(t\) relative to an upper or lower arc of \(D_p\) is determined by comparing the ranks of \(t_y,p_y\) and testing \(t\in D_p\).
Every event abscissa \(e\) is stored as the pair of the numbers of points with abscissa less than \(e\) and at most \(e\).
If the rank of \(t_x\) shows \(t_x=e\), the test uses the closed intervals of both adjacent slab versions.

A query first tests \(t\in D_s\) for distance one. It then returns two if \(t\) belongs to any of the \(O(\log n)\) disk unions for \(s\), and reports \(d_{\rm hop}(s,t)>2\) otherwise. Each comparison tests \(t\in D_p\) in \(O(\log^2 n)\) time, so each union takes \(O(\log^3 n)\) time, and the query takes \(O(\log^4 n)\) time. The sorted sets, the unions, and their search trees take \(O(n^{5/3})\) space and \(O(n^{5/3}\log n)\) construction time in total.
\end{proof}

\subsection{Weighted Distance}

\lengthdistance*

For each scale, we store budgets of distances to grid cells, and a query combines two budgets through a common cell.
We use part~(ii) of \Cref{lem:spanner}, the linear-size directed spanner of An and Oh~\cite[Theorem~5]{an2022reachability}.
For a subgraph \(H\) of \(G\), write \(d_H\) for its weighted distance.
Each endpoint stores the IDs of its cells, so a query only compares cell IDs and sums of stored lengths.

\begin{proof}
Put \(\tau=\eps/3\), and compute the spanner \(H\) of \Cref{lem:spanner}. Use the division at scale \(r=\lceil n^{2/3}\rceil\). Store \(d_H(s,t)\) for pairs in the same region. For each region \(C\), order each bidirected clique arbitrarily to obtain a cover by \(O(\sqrt r)\) transitive paths in \(G\). If \(s\notin C\) and \(t\in C\) is reachable, some vertex of a shortest \(s\)-to-\(t\) path in \(H\) lies on one of these transitive paths, since \(H\) is a subgraph of \(G\).

The arc between two ordered indices on a transitive path can be long. We bound its length by requiring the two vertices to lie in the same grid cell. Let \(d_{\min}\) be the smallest interpoint distance. Let \(\Lambda=2+\lceil\log_2(n\Phi)\rceil\), and use the \(\Lambda\) scales \(D=2^jd_{\min}\) for \(0\le j<\Lambda\). At scale \(D\), take a grid of squares of side \(\gamma=\tau D/8\), with the same origin at all scales, and budgets \(0,\gamma,\ldots,\lceil D/\gamma\rceil\gamma\).

Fix a transitive path in the cover of \(C\). For each source \(s\), consider the grid cells meeting the disk of radius \(D\) about \(s\). For each such cell and each budget \(a\), store the first index of a vertex \(x\) in the cell with \(d_H(s,x)\le a\). For a target \(t\in C\), use the cells meeting the disk of radius \(D\) about \(t\), and store the last index of a vertex \(y\) with \(d_H(y,t)\le b\) for each budget \(b\). Every vertex on a path of length at most \(D\) from \(s\) or to \(t\) lies in the corresponding disk, so its cell is listed. Each endpoint has \(O_\eps(1)\) cells and budgets at this scale.

At a given scale, inspect all common cells and budget pairs for each path in the target region. If both indices exist and the first is at most the last, use the candidate \(a+b+2\gamma\). This upper bounds \(d_{\rm len}(s,t)\). Indeed, let \(x\) and \(y\) be the vertices at the two indices. They are equal or \(x\) has an arc to \(y\) in \(G\), and \(|xy|\le\sqrt{2}\gamma\). The arc \(x\to y\) may be missing from \(H\), but the walk \(s\to x\to y\to t\) exists in \(G\) (\Cref{fig:candidate}). Call the scale \emph{feasible} if any path yields a candidate.

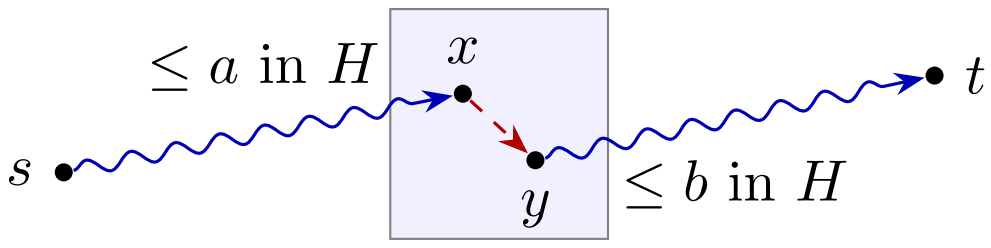
\begin{figure}[t]
    \centering
    \begin{tikzpicture}[x=0.8cm,y=0.8cm,
        pt/.style={circle,fill=black,inner sep=1.2pt},
        arc/.style={-{Stealth[length=2mm]},semithick,dashed,red!70!black},
        walk/.style={-{Stealth[length=2mm]},semithick,blue!70!black,decorate,decoration={snake,amplitude=0.5mm,segment length=3mm,post length=1.5mm}}]
        \draw[gray,fill=blue!6] (2.7,-0.35) rectangle (4.5,1.55);
        \node[pt,label=left:{\(s\)}] (s) at (0,0.2) {};
        \node[pt,label=above:{\(x\)}] (x) at (3.3,0.85) {};
        \node[pt,label=below:{\(y\)}] (y) at (3.9,0.3) {};
        \node[pt,label=right:{\(t\)}] (t) at (7.2,1.0) {};
        \draw[walk] (s) -- node[above=4pt,black] {\(\le a\) in \(H\)} (x);
        \draw[arc] (x) -- (y);
        \draw[walk] (y) -- node[below=4pt,black] {\(\le b\) in \(H\)} (t);
    \end{tikzpicture}
    \caption{A candidate \(a+b+2\gamma\). The vertices \(x\) and \(y\) share a grid cell of side \(\gamma\), so the arc \(x\to y\) of \(G\) (dashed) has length at most \(\sqrt2\gamma\).}
    \label{fig:candidate}
\end{figure}

For a pair in one region the stored spanner distance has stretch at most \(1+\tau\). For an exterior source with \(d_H(s,t)<\infty\), take the first scale \(D\ge d_H(s,t)\).
Since \(d_H(s,t)\ge d_{\min}\), we have \(D<2d_H(s,t)\). Let \(x\) be a vertex where a shortest path in \(H\) meets a transitive path of the cover. Its cell occurs in both endpoint lists since Euclidean displacement is at most path length. Round \(d_H(s,x)\) and \(d_H(x,t)\) up to multiples of \(\gamma\). The index of \(x\) witnesses that these two budgets are feasible. The resulting candidate is at most
\[
    d_H(s,t)+4\gamma \le (1+\tau)d_H(s,t)
      \le (1+\tau)^2 d_{\rm len}(s,t)
      \le (1+\eps)d_{\rm len}(s,t).
\]

It suffices to evaluate the candidates at three scales. Feasibility persists when \(D\) doubles. Indeed, the two witness vertices remain in the same cell of the coarser grid, and this cell meets the larger endpoint disks. Rounding each budget up to the next multiple of the doubled spacing keeps it within the doubled maximum budget. Find the first feasible scale \(D_0\) by binary search, returning \(\infty\) if none exists. The scale \(D\) used in the stretch proof is feasible, so \(D_0\le D\). Conversely, every candidate at \(D_0\) costs at most \(2(D_0+\gamma_0)+2\gamma_0\), where \(\gamma_0=\tau D_0/8\). Since it certifies a walk in \(G\) and \(H\) is a \((1+\tau)\)-spanner, we have
\[
    d_H(s,t)\le (1+\tau)(2+\tau/2)D_0<4D_0.
\]
Thus \(D\) is one of \(D_0,2D_0,4D_0\). Return the minimum candidate over these scales.

There are \(O(n/r)\) regions, \(O(\sqrt r)\) paths per region, and \(O_\eps(1)\) entries per endpoint and path at each scale. This gives \(O_\eps(nr+(n^2/\sqrt r)\Lambda)\) space. Testing one scale costs \(O_\eps(\sqrt r)\) time, so the binary search and the three final evaluations cost \(O_\eps(\sqrt r\log(2\Lambda))\) time.

For construction, compute all spanner distances by running Dijkstra's algorithm from each vertex in \(O_\eps(n^2\log n)\) time. For one region and scale, scan the vertices of its paths once per endpoint, updating the first or last indices for the corresponding cell and budgets. Each scan and initialization takes \(O_\eps(n)\) time since the paths are disjoint. Thus the labels take \(O_\eps((n^3/r)\Lambda)\) time to construct. Substituting \(r=\lceil n^{2/3}\rceil\) and \(\Lambda=O(\log(n\Phi))\) proves the theorem.
\end{proof}

\end{document}